\documentclass[letterpaper,twocolumn,10pt]{article}
\usepackage{usenix-2020-09}

\usepackage{tikz}
\usetikzlibrary{positioning,fit,arrows.meta,calc,backgrounds}
\usepackage{circledsteps}
\usepackage{amsmath}
\usepackage{xspace}
\usepackage{url}
\usepackage[most]{tcolorbox}

\usepackage{xcolor}
\usepackage{caption}

\usepackage{xurl}
\usepackage{hyperref}
\usepackage{balance}
\usepackage[normalem]{ulem}
\usepackage{graphicx}
\usepackage{algorithm}
\usepackage{algpseudocode}
\usepackage{multirow}
\usepackage{subcaption}
\usepackage{enumitem}
\usepackage{booktabs} 
\usepackage{soul}
\usepackage{textcomp}
\usepackage{pifont}
\usepackage[T1]{fontenc}
\usepackage{inconsolata}
\usepackage{adjustbox}
\usepackage{wrapfig}
\usepackage{microtype}
\usepackage{amssymb}
\usepackage{bbm}
\usepackage{tabularx}
\usepackage{bbding}

\newcommand{\cmark}{\ding{51}}%

\newenvironment{denseitemize}{
	\begin{itemize}[topsep=2pt, partopsep=0pt, leftmargin=1.5em] %
		\setlength{\itemsep}{3pt}
		\setlength{\parskip}{0pt}
		\setlength{\parsep}{0pt}
	}{\end{itemize}}

\newcommand{\PHB}[1]{\noindent\textbf{#1}\hspace{0.5em}}
\newcommand{\PHM}[1]{\vspace{.4em}\noindent\textbf{#1}\hspace{0.5em}}

\newcommand{\SystemName}{\textsc{ROCK}\xspace}

\newcounter{implication}

\begin{document}
\pagenumbering{arabic}

\date{}

\title{Agentic Sandboxes in the Wild: Workloads, Resource Use, and Failures}
\author{%
  \textnormal{Wei Gao\textsuperscript{1}%
  {\hypersetup{linkcolor=black}\thanks{Wei Gao and Dong Chen contributed equally.}}\kern.4em,
  Dong Chen\textsuperscript{1}\footnotemark[1]\kern.4em, Lunxi Cao\textsuperscript{1},
  Yuheng Zhao\textsuperscript{1}, Shuaibing Zhao\textsuperscript{2},
  Zhongwen Li\textsuperscript{2}, Wanhe An\textsuperscript{2}}\\
  \textnormal{Fangwen Dai\textsuperscript{2},
  Zhehong Wu\textsuperscript{2}, Jiachen Zhang\textsuperscript{2},
  Jiaqi Wu\textsuperscript{2}, Junbo Zhang\textsuperscript{2}, Kezhong Yan\textsuperscript{2}}\\
  \textnormal{Yulin Zhu\textsuperscript{2}, Nan Ya\textsuperscript{2},
  Jing Li\textsuperscript{2}, Wanxi Deng\textsuperscript{2},
  Wei Wang\textsuperscript{1}\thanks{Corresponding author.
  \href{mailto:weiwa@cse.ust.hk}{\texttt{weiwa@cse.ust.hk}}}}\\
  \textsuperscript{1}Hong Kong University of Science and Technology
  \qquad \textsuperscript{2}Alibaba Group%
}

\setlength{\floatsep}{3pt plus 2pt minus 1pt}
\setlength{\textfloatsep}{3pt plus 2pt minus 1pt}
\setlength{\intextsep}{3pt plus 2pt minus 1pt}
\setlength{\abovecaptionskip}{3pt plus 2pt minus 2pt}
\setlength{\belowcaptionskip}{3pt plus 2pt minus 2pt}
\setlength{\abovedisplayskip}{3pt plus 2pt minus 2pt}
\setlength{\belowdisplayskip}{3pt plus 2pt minus 2pt}

\maketitle

\begin{abstract}
Agentic AI turns sandboxed execution into a cluster service: tasks need isolated
environments that preserve state across turns, start quickly under large-scale
fan-out, and safely execute model-generated actions. We present \SystemName{}, a
production sandbox platform that has served agentic workloads at Alibaba
for over a year across tens of clusters. Its design preserves execution
context across actions and allows resources to be configured independently
of OCI images. Traffic separation, backend rate limiting, and selective
warming support sandbox creation under large fan-out. Runtime isolation,
resource limits, configurable action constraints, and health monitoring provide
layered failure containment and recovery.

We analyze three months of cluster traces and one month of gateway
logs\footnote{The traces will be released upon publication.}
from three production clusters, covering millions of sandboxes and
billions of requests, with controlled experiments and
production incidents. Four findings emerge:
(1) sandbox demand is highly skewed across experiments and bursty over time;
(2) sandboxes retain sparsely used CPU and memory while preserving
execution state;
(3) creation-path optimization must account for synchronized fan-out,
while image diversity and GPU/GUI characteristics warrant dedicated
treatment; and
(4) production incidents motivate \SystemName{}'s layered failure
containment and recovery mechanisms.
These findings reveal opportunities for resource autoscaling,
decoupling execution state from allocated resources, and
selective image caching and sandbox prewarming.
\end{abstract}

\section{Introduction}
\label{sec:introduction}

Large language models (LLMs) are increasingly used not only to generate text but
to operate software environments for agentic AI: they call
tools~\cite{hao2025exploringsuperiorfunctioncalls,wu2025agenticreasoningstreamlinedframework},
browse
applications~\cite{song2025r1searcherincentivizingsearchcapability,jin2025searchr1trainingllmsreason,jiang2025deepretrievalhackingrealsearch},
and control
computers~\cite{luo2025guir1generalistr1style,lu2025uir1enhancingefficientaction,liu2025infigui}
while deciding next move based on the feedback each action returns. This shift
puts \emph{sandboxed agentic execution} on the critical path. Sandboxes execute
agent actions in isolation and retain their effects across successive turns, turning
agentic tasks into \emph{trajectories}: model calls produce sandbox
actions, observations feed later steps, and environment state accumulates. At
production scale, managing this runtime per application is costly and
error-prone, motivating shared \emph{agentic sandbox clusters}.

Such a cluster must first accommodate workload heterogeneity. Its sandboxes
differ along several axes: how they arrive (e.g., \emph{batch} RL training and
evaluation versus \emph{interactive} serving and debugging), what they request
(e.g., \emph{CPU-only} versus \emph{GPU-backed}), and what they run (e.g.,
software-repair, browser, and desktop images). Taken together, these differences
require the shared substrate to meet three goals: \emph{efficiency},
\emph{scalability}, and \emph{fault tolerance}. Efficiency means serving sandbox
workloads without delaying agentic tasks while keeping cluster-wide utilization
high. Scalability means absorbing bursts of thousands of sandbox creations with
low per-sandbox creation latency---this matters because batch workloads fan out
synchronously. Fault tolerance means containing sandbox failures and providing
sandbox recovery when a sandbox cannot serve requests any more, because
unpredictable commands can trigger resource, process, and filesystem faults at
runtime.

This paper introduces \SystemName{}, a sandbox platform that has served agentic
workloads for over a year across tens of production clusters. We describe how it
supports the three goals and then characterize its workloads and cluster
behavior.

\PHM{System overview.} \SystemName{} comprises five core components:
\texttt{Admin} (the gateway and control tier), \texttt{Operator} (the scheduling
layer), \texttt{Worker} (a sandbox host), \texttt{Rocklet} (an in-sandbox action
server), and \texttt{EnvHub} (an environment image registry). \texttt{Admin}
serves two request classes: \emph{control-plane requests} that manage sandbox
lifecycles and query status, and \emph{data-plane requests} that execute actions
and interact with running sandboxes. For sandbox creation, \texttt{Admin}
resolves the requested environment to an OCI image~\cite{oci-image-spec} through
\texttt{EnvHub} and submits the request to \texttt{Operator} for placement on a
\texttt{Worker}, which launches the image through Docker/containerd and starts
\texttt{Rocklet} inside the sandbox. \texttt{Admin} uses sandbox metadata to
forward subsequent interaction requests to \texttt{Rocklet} over HTTP, reusing
pooled connections across requests.

\SystemName{} meets the three design goals. For \emph{efficiency},
\texttt{Rocklet} preserves execution context in stateful sessions to reduce
action latency by avoiding replay of earlier actions. \SystemName{} allows
resources to be specified independently of the OCI image, so CPU/GPU, memory,
and disk allocations can match task requirements and potentially improve
resource utilization. For \emph{scalability}, \texttt{Admin} serves these two
request classes through separate replica pools, allowing them to scale
independently and reducing interference with sandbox creation. \texttt{Operator}
limits the rate of sandbox creation requests sent to the scheduling backend,
reducing the risk that backend overload disrupts creation across the cluster,
especially under large fan-out. \texttt{Worker}-local image caching, background
pre-pulling, and warm pools reduce on-demand startup delays. For \emph{fault
tolerance}, \SystemName{} strengthens the sandbox substrate with Kata-based
VM~\cite{kata-containers} isolation and runtime enforcement of resource limits.
\texttt{Rocklet} supports configurable action constraints through restricted-user
sessions and pre-execution command filtering to reduce in-sandbox damage, while
platform telemetry provides early warning of potential failures in sandboxes and
\texttt{Worker} nodes, enabling prompt mitigation.

\PHM{Production characterization.} Our analysis draws on three complementary sources of evidence. First,
three months of traces from three production clusters cover about 18M distinct
sandboxes and 8.4M observed sandbox-hours, while the one-month gateway trace
contains about 2B requests. Together, these traces quantify workload
skew, resource utilization, sandbox time breakdown, request traffic, and image
diversity (\S\ref{sec:cluster-characterization}). Second, we study GPU/GUI sandboxes
separately to examine accelerator-capacity contention and expensive environment
initialization, motivating GPU capacity autoscaling and GUI prewarming
(\S\ref{sec:gpu-gui-characterization}). Third, we examine representative
incidents from a one-year production deployment to strengthen the system's
fault-tolerance mechanisms (\S\ref{sec:sandbox-failures}). These measurements
yield four key findings.

\emph{\uline{1) Workload skew spans sandbox lifetimes, experiment sizes, and
  temporal demand.}} Sandbox lifetimes have long tails, experiment demand is
  concentrated, and concurrent sandbox counts fluctuate sharply over time. A
  small fraction of experiments accounts for most sandbox-hours. Large
  experiments, particularly those for RL training and evaluation, launch many
  sandboxes concurrently, creating bursts of aggregate resource demand.
  Accounting for experiment-level demand in capacity provisioning and admission
  could reduce idle capacity while accommodating demand bursts
  (\S\ref{subsec:workload-imbalance}).

\emph{\uline{2) Preserving execution state exacerbates substantial resource underutilization.}}
  Stateful sessions dominate data-plane traffic and persist across agentic turns.
  Our traces show that most sandboxes use only a small fraction of their
  allocated CPU and memory. Preserving execution state further reduces effective
  utilization because sandboxes retain resource reservations during long idle
  periods between turns. This observation suggests decoupling sandbox state from
  compute resources, enabling independent resource management to alleviate
  underutilization
  (\S\ref{subsec:resource-utilization}--\ref{subsec:sandbox-traffic}).

\emph{\uline{3) Bursty demand and diverse environments constrain sandbox creation.}}
  Creation latency grows with fan-out in stress tests, and synchronized batches
  wait for their slowest sandbox. Creation requests span tens of thousands of image
  tags, limiting the coverage of a small warm pool. GPU and GUI sandboxes face additional creation constraints:
  GPU requests queue for scarce capacity, while GUI sandboxes require costly
  guest-disk preparation and VM boot. Addressing them calls for
  capacity scaling, image caching that exploits shared layers, and selective
  prewarming
  (\S\ref{subsec:sandbox-traffic}--\ref{subsec:stress-ladder},
  \S\ref{sec:gpu-gui-characterization}).

\emph{\uline{4) Representative incidents motivate layered fault tolerance.}}
  Production incidents expose failures in host isolation, protection of
  in-sandbox management processes, and control of shared resource pressure.
  \SystemName{} addresses these distinct failure paths through complementary
  safeguards: Kata-backed VM isolation, configurable action constraints,
  per-sandbox resource limits, and telemetry-informed recovery. With these
  safeguards deployed, request-level failure rates are low in the observed
  production window, and recovery is typically fast among the observed incidents
  (\S\ref{sec:sandbox-failures}).

\PHM{Contributions.} We make the following contributions:
\begin{denseitemize}
  \item We present the design and production operation of \SystemName{}
  (\S\ref{sec:overview}), a sandbox platform that provides sandbox hosting, in-sandbox action execution, and environment
  materialization for heterogeneous agentic workloads.

  \item We characterize a production agent sandbox deployment
  (\S\ref{sec:cluster-characterization}), covering about 18M sandboxes,
  8.4M sandbox-hours, and 2B gateway requests. The characterization links
  workload skew, resource utilization,
  time breakdown, request traffic, image diversity, and failures to concrete
  cluster-management decisions. Controlled stress tests further assess the
  optimized creation path under large fan-out.

  \item We analyze representative production incidents for sandboxes
  (\S\ref{sec:sandbox-failures}), showing how isolation gaps, exposed management
  processes, and shared resource pressure become operational fault sources and
  motivate deployed safeguards.

  \item We examine potential optimizations for production sandbox management
  (\S\ref{sec:eval}), including resource sizing and autoscaling, resource
  reclamation, and selective warming.
\end{denseitemize}

\section{Background and Requirements}
\label{sec:background}

\PHB{Agentic workloads and sandboxes.}
An agentic task keeps state across turns: commands write files, start processes,
change shell context, and produce observations for the next model invocation. A
\emph{sandbox} is the isolated runtime that executes agent actions and keeps
state across turns.
The client creates it, interacts while
the model reasons between turns, and stops it when the task ends.

The sandbox platform serves different workload regimes. Batch traffic from RL training
and evaluation fans out to many sandboxes at step boundaries and waits for the last one
to become usable~\cite{areal}. In contrast, interactive traffic such as online serving
or developer debugging arrives independently and tends to keep sandboxes resident longer.
Sandboxes also differ in requested resources (CPU-only versus GPU-backed) and image type
(SWE, browser, or GUI). SWE images often capture a task-specific repository
state~\cite{swe-bench,deepswe2025}. Browser images can be shared across many navigation
tasks~\cite{webshop}. GUI images include a display stack and can occupy tens of gigabytes.
These dimensions co-vary across sandboxes rather than forming a few distinct classes
(\autoref{tab:sandbox-taxonomy}), requiring a shared platform to accommodate a
heterogeneous mix of agentic workloads within a single cluster.

\begin{table}[t]
\centering
\caption{Representative agentic workloads. The
dimensions co-vary rather than defining disjoint workload classes.
Game-environment RL includes \texttt{Minecraft} and \texttt{Don't Starve}.}
\label{tab:sandbox-taxonomy}
\scriptsize
\setlength{\tabcolsep}{3pt}
\begin{tabular*}{\linewidth}{@{\extracolsep{\fill}}llll@{}}
\toprule
\textbf{Workload} & \textbf{Traffic} & \textbf{Resource} & \textbf{Image} \\
\midrule
SWE RL~\cite{swe-bench,swegym,swesmith,r2egym} & batch & CPU & SWE \\
Developer debugging & interactive & CPU & SWE \\
Web-navigation RL~\cite{webshop,webarena,browsecomp} & batch & CPU & browser \\
Online agent serving~\cite{openhands,openclaw} & interactive & CPU & SWE/browser \\
Terminal/SWE evaluation~\cite{terminalbench3,terminalbench4,swemarathon} & batch & CPU/GPU & SWE \\
Game-environment RL & batch & CPU & GUI \\
\bottomrule
\end{tabular*}
\end{table}

\label{subsec:requirements}
\PHM{Design goals.}
An efficient agentic sandbox platform should meet three goals: \emph{efficiency}, \emph{scalability}, and \emph{fault tolerance}.

\emph{\uline{1) Efficiency.}}
Efficiency requires both timely sandbox execution and proportional use
of cluster capacity. For \emph{latency}, the platform should
execute actions fast because action delays accumulate across the
multiple turns of an agentic task. For \emph{resource}, it
should use cluster capacity in proportion to actual sandbox demand while
maintaining high cluster-wide utilization without degrading sandbox
execution. Workload heterogeneity creates a tension between these objectives:
resource requirements and latency sensitivity vary across tasks.
Provisioning for demanding or latency-sensitive
workloads can leave capacity underutilized when serving lighter tasks.

\emph{\uline{2) Scalability.}}
Sandbox creation involves multiple stages, including request admission,
image preparation, resource allocation, and runtime startup. A delay at
any stage postpones sandbox readiness. Moreover, batch workloads can
create up to $10,000$ sandboxes and synchronize at a readiness barrier,
so the slowest sandbox determines when the batch can proceed.
Prewarming sandboxes naturally reduces creation latency. However, requested
images differ in their system dependencies and initialization costs, making
it expensive to maintain prewarmed sandboxes for every image.

\emph{\uline{3) Fault tolerance.}}
Model-generated commands can exhaust CPU/GPU, memory, or disk resources,
alter system settings, or terminate processes required for sandbox operation.
The resulting failures can disrupt the originating sandbox, interfere with
co-located sandboxes, or affect the shared host. They may also leave a sandbox
running but unable to serve requests reliably. Fault tolerance therefore
requires containing failure effects and restoring service promptly.

\PHM{Industry sandbox platforms.}
Table~\ref{tab:solution-comparison} summarizes platform capabilities
relevant to the three design goals.
Kubernetes~\cite{k8s} manages sandboxes as generic containerized workloads,
supporting OCI images~\cite{oci-image-spec} and configurable resource requests and limits.
Sandboxes can retain execution state across agent turns while running,
reducing repeated setup and reconstruction of execution context.
Serverless platforms such as Alibaba FC~\cite{alibabaFC} and
Knative~\cite{knative} enable low-overhead scalability, but do not guarantee
execution state preservation across invocations.
E2B~\cite{e2bdev2026} provides snapshot-based agent sandboxes for fast startup,
while Daytona~\cite{daytona2026} provides OCI-based sandboxes with configurable
resource allocations.
AgentENV~\cite{agentenv} and Agent Substrate~\cite{agentsubstrate}
further reduce startup overhead through techniques such as optimized image
loading, snapshotting, and image sharing.
Caching and prewarming trade storage and runtime capacity for faster
startup, with benefits depending on image-reuse granularity and the
available resource budget.
E2B~\cite{e2bdev2026} and AgentENV~\cite{agentenv} use
Firecracker~\cite{firecracker} for VM-backed isolation, while
Agent Substrate~\cite{agentsubstrate} supports
Kata~\cite{kata-containers}.
Daytona~\cite{daytona2026} supports both container and VM runtimes. 
However, publicly available cluster-scale evidence on agentic sandbox workloads,
resource use, and failure behavior remains limited.
Our production traces and incident records from \SystemName{}
characterize these dimensions in a deployed sandbox service.

\begin{table}[t]
  \centering
  \caption{Comparison of \SystemName{} with representative industry sandbox platforms.
  Evidence denotes publicly reported production traces or incident
  analyses. ``--'' indicates none.}
  \label{tab:solution-comparison}
  \scriptsize
  \setlength{\tabcolsep}{2.5pt}
  \begin{tabularx}{\linewidth}{@{}Xcccc@{}}
  \toprule
  \textbf{System} & \textbf{State} & \textbf{Env. Format} &
  \textbf{Isolation} & \textbf{Evidence} \\
  \midrule
  Kubernetes~\cite{k8s} & generic & OCI & container & -- \\
  Serverless~\cite{alibabaFC,knative} & -- & mixed & provider & -- \\
  E2B~\cite{e2bdev2026} & \cmark & template & Firecracker & -- \\
  Daytona~\cite{daytona2026} & \cmark & OCI & container/VM & -- \\
  AgentENV~\cite{agentenv} & \cmark & OCI & Firecracker & -- \\
  Agent Substrate~\cite{agentsubstrate} & \cmark & OCI & gVisor/Kata & -- \\
  \SystemName{} & \cmark & OCI & Kata+constraints & trace/incidents \\
  \bottomrule
  \end{tabularx}
\end{table}

\section{\SystemName{} Design}
\label{sec:overview}

\SystemName{} sits between agent clients and a heterogeneous resource pool,
turning sandboxed execution into a managed, observable cluster service that
admits sandbox requests, delegates placement, proxies actions, accounts for
resource use, detects failures, and coordinates recovery. Its deployed
mechanisms supports execution context preservation, fast and reliable creation
under fan-out, and sandbox containment plus recovery. The production traces in
\S\ref{sec:cluster-characterization}--\ref{sec:sandbox-failures} assess these
mechanisms and uncover several optimization opportunities.

\subsection{Architecture and Workflow}
\label{subsec:architecture}

\begin{figure}[t]
\centering
\includegraphics[width=0.97\columnwidth, trim=32pt 75 210 6,clip]{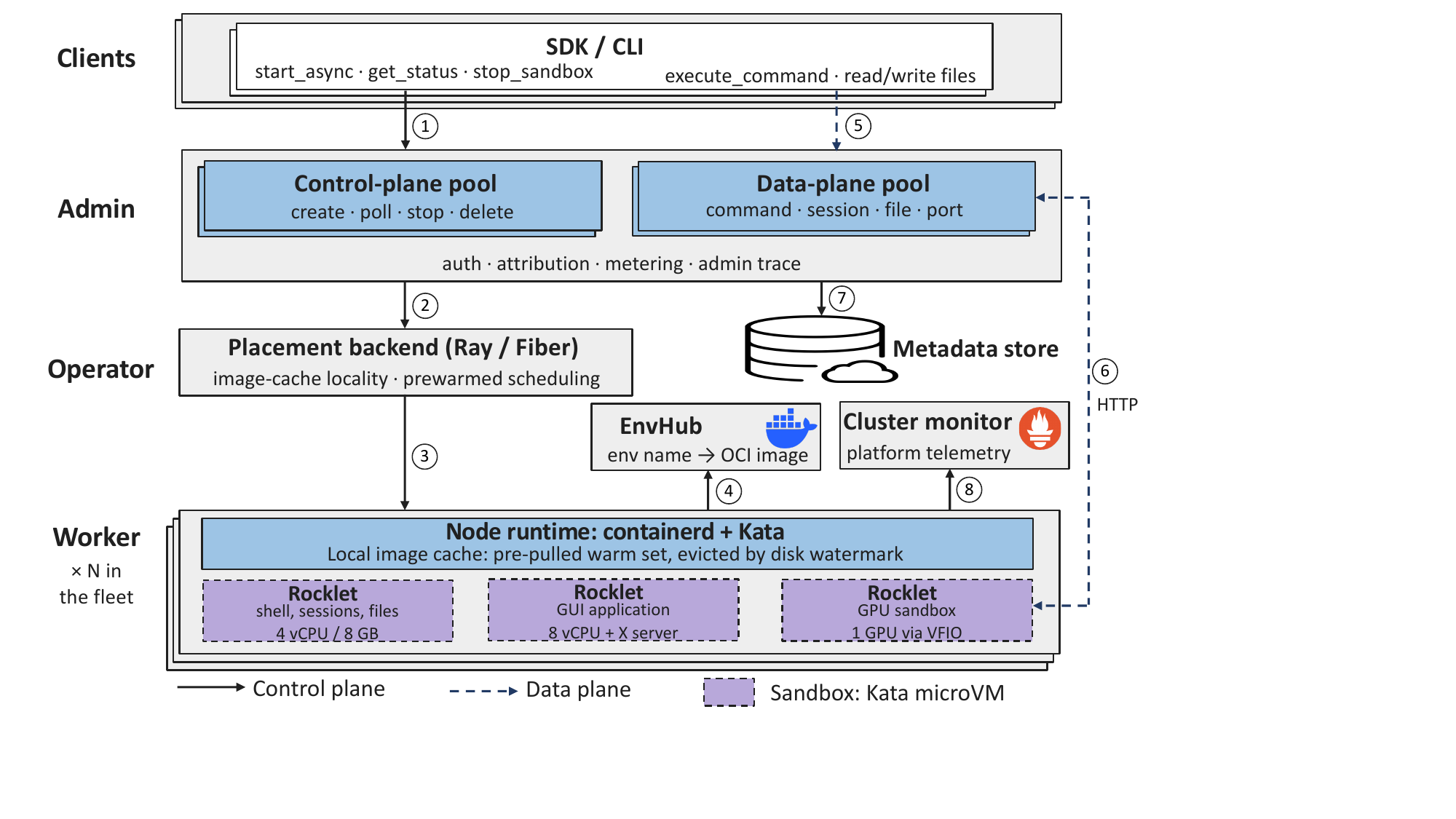}
\caption{\SystemName{} architecture and workflow.}
\label{fig:arch}
\vspace{-5pt}
\end{figure}

\PHB{Architecture.} Figure~\ref{fig:arch} shows the architecture of
\SystemName{} and its main components. \texttt{Admin}\footnote{We name
\texttt{Admin} the gateway tier, and we use two terms interchangeably.} is the
gateway and control tier. \texttt{Operator} is the pluggable scheduling layer
that interfaces with placement backends (e.g., Ray~\cite{ray} and
Fiber\footnote{Fiber is a performance-optimized cluster manager used in
Alibaba.}). \texttt{Worker}s host sandboxes with user-configured CPU/GPU,
memory, and disk resources. Each sandbox runs a \texttt{Rocklet} action server
for session management, command execution, and file operations. \texttt{EnvHub}
maps registered environment names to OCI image references. A shared metadata
store maintains sandbox lifecycle state, placement, and routing information for
\texttt{Admin} replicas. \SystemName{} uses Prometheus~\cite{prometheus} as the
cluster monitor to collect telemetry from \texttt{Workers}, supporting resource
monitoring and failure alerts.

Clients access \texttt{Admin} through SDK or CLI. 
The issued requests fall into two classes: (1) \emph{control-plane requests} create,
stop, or delete sandboxes and check their readiness and liveness; (2)
\emph{data-plane requests} run commands, maintain sessions, transfer files, or
proxy ports in running sandboxes. Both classes share one logical endpoint but
use separate \texttt{Admin} replica pools. This allows interaction traffic to
scale independently and reduces interference with creation requests.

\PHM{Workflow.}
To create a sandbox, a client submits an OCI image reference, CPU/GPU,
memory, and disk requirements, and an experiment identifier to \texttt{Admin}
(\Circled{1}).
The experiment identifier groups sandboxes from the same workload for
attribution, metering, and trace analysis; each sandbox remains the unit
of placement, isolation, and routing. \texttt{Admin} validates the request and
forwards it to \texttt{Operator} (\Circled{2}). \texttt{Operator} translates the request into
backend-specific resource and placement requests, and the configured backend
selects a \texttt{Worker} (\Circled{3}). For a new instance, the \texttt{Worker} runtime
pulls the image from \texttt{EnvHub} (\Circled{4}) or reuses a locally cached copy, then
launches the sandbox through Docker/containerd with Kata as the default
production isolation runtime. \texttt{Rocklet} starts inside the sandbox to serve
subsequent interaction requests from \texttt{Admin}.

Once the sandbox is running, clients address it by sandbox identifier through
\texttt{Admin}'s data-plane pool (\Circled{5}). \texttt{Admin} uses sandbox
metadata to route interaction requests (e.g., commands and file operations) to
the target \texttt{Rocklet} over HTTP, reusing pooled connections across requests
(\Circled{6}). 

Throughout each sandbox's lifecycle, \texttt{Admin} maintains its state and routing
information in the shared metadata store (\Circled{7}) and logs control-plane
and data-plane requests for the traffic analysis in
\S\ref{subsec:sandbox-traffic}. Cluster monitor collects \texttt{Worker} telemetry
for monitoring and failure alerts (\Circled{8}).

\subsection{Stateful Sandbox Execution}
\label{subsec:session}

\SystemName{} exposes a unified interface for managing sandboxes,
especially configuring resources at creation time.

\PHM{Sandbox interface.}
A sandbox is the unit clients create within an experiment and later address by sandbox identifier.
Its interface combines lifecycle operations, such as \texttt{start} and \texttt{stop}, with
interaction operations on a running sandbox, such as \texttt{execute},
\texttt{run\_in\_session}, and \texttt{upload}. \texttt{Admin} exposes
this interface at the service boundary and routes interaction requests to
\texttt{Rocklet} inside the target sandbox.
\SystemName{} adopts an OCI-first design that decouples reusable
Docker-compatible images from per-request CPU/GPU, memory, and disk
allocations. This allows clients to configure resources at sandbox
creation to match task requirements, potentially improving resource
utilization (\S\ref{subsec:eval-resource-reclamation}).

\PHM{Resident sandbox and persistent session.}
\texttt{Rocklet} runs commands through \texttt{execute} in a new subprocess
or \texttt{run\_in\_session} in a persistent shell identified by session
name. File APIs and both command modes access the same sandbox filesystem,
preserving filesystem changes across calls throughout the sandbox's lifetime.
Each session also retains its working directory, environment variables,
and background processes. Subsequent actions reuse this state directly,
avoiding the latency overhead of replaying earlier actions.
\S\ref{subsec:resource-utilization}--\ref{subsec:sandbox-traffic}
characterize resource utilization, time outside command execution,
and session usage.

\subsection{Creation-Path Scaling and Optimization}
\label{subsec:creation}

The creation path spans request admission, image preparation,
resource allocation, and runtime startup. In batch workloads, slow starts
or creation failures can delay the entire batch.
\SystemName{} uses separate \texttt{Admin} pools to reduce data-plane interference
and backend rate limits to protect the scheduling backend from creation
bursts. Image caching and selective warming reduce startup work.

\PHM{Separate \texttt{Admin} pools and rate-limited scheduling requests.}
Bursty creation traffic can overload the scheduling backend.
\texttt{Operator} rate-limits creation submissions to protect the scheduling backend
and reduce creation failures, at the cost of submission delay.
\texttt{Admin} serves control-plane and data-plane requests through separate,
independently scalable replica pools, reducing interference between
sandbox creation and ongoing interactions.

\PHM{Image locality and configurable warm pools.}
\texttt{EnvHub} maps environments to OCI images with preinstalled dependencies.
\SystemName{} allows to cache these images on \texttt{Worker}-local disks and supports background
pre-pulling to reduce image materialization cost during sandbox creation.

Warm pools keep configurable numbers of prewarmed sandboxes by image
and resource configuration. Requests that hit a matching prewarmed
sandbox bypass startup. After each task, the used sandbox is destroyed
and replaced. Since warm pools reserve resources, we use them selectively
for startup-latency-sensitive workloads (e.g., GUI sandbox).
\S\ref{subsec:time-breakdown} characterizes the startup latency tails, while \S\ref{subsec:sandbox-traffic} measures the image diversity that
limits warm-pool coverage.

\subsection{Failure Containment and Recovery}
\label{subsec:isolation}

\SystemName{} combines isolation and resource limits to limit failure
propagation across sandboxes, configurable action constraints to protect
in-sandbox management services, and detection and recovery to restore
service after failures.

\PHM{Resource and substrate boundaries.}
The \texttt{Worker}-local runtime enforces per-sandbox CPU and memory limits
through cgroups~\cite{cgroups} and caps root-filesystem size where the storage
backend supports project quotas. These limits constrain resource
consumption during execution and reduce interference among
co-located sandboxes. \SystemName{} uses Kata as its default isolation
runtime, placing each sandbox in a VM with its own guest kernel~\cite{kata-containers}.
This boundary limits the impact of model-generated actions on
other sandboxes and the \texttt{Worker}. \texttt{Worker}s retain the Docker/containerd
launch path.

\PHM{Configurable action constraints.}
Resource limits and Kata reduce failure propagation across sandboxes,
but model-generated commands can still disrupt in-sandbox management
services such as \texttt{Rocklet}. \SystemName{} supports two optional action
constraints. Clients can run agent sessions under a restricted user
identity, so the kernel denies operations that exceed that identity's
permissions. In production, \texttt{Rocklet} performs pre-execution command filtering
using a configured blacklist. These constraints reduce exposure to
destructive actions, but do not fully isolate \texttt{Rocklet} from agent
execution within the same sandbox.

\PHM{Health monitoring.}
Containment limits damage but does not ensure running sandbox
responsiveness. \texttt{Admin} probes \texttt{Rocklet} to check service health, while
cluster monitor uses \texttt{Worker} telemetry to track resource usage in sandboxes
and on \texttt{Worker}s. Health checks and resource alerts help identify degraded
sandboxes even when they remain running, guiding operators to relieve
resource pressure or recreate affected sandboxes when necessary.
\S\ref{sec:sandbox-failures} characterizes these operational responses
and observed recovery behavior in production.

\section{\SystemName{} in Production}
\label{sec:cluster-characterization}

\S\ref{sec:overview} describes how \SystemName{} serves a sandbox; this section
characterizes the workloads it serves
(\S\ref{subsec:trace-workload-overview}--\ref{subsec:sandbox-traffic}) and
\SystemName{}'s performance under stress tests (\S\ref{subsec:stress-ladder}).
GPU/GUI sandboxes (\S\ref{sec:gpu-gui-characterization}) and failures
(\S\ref{sec:sandbox-failures}) follow in dedicated sections.

\subsection{Trace Overview}
\label{subsec:trace-workload-overview}

Our traces span June 1--August 31, 2026, across three production clusters
(denoted by \texttt{C1}, \texttt{C2}, and \texttt{C3}) that vary by more than $2\times$ in
capacity and differ in workload mix (\autoref{tab:trace-summary}). Of the two
$\sim$50K-core clusters, one primarily serves SWE evaluation and ad hoc tasks,
while the other serves data synthesis and RL training. The smaller cluster
primarily serves RL training. Together, they provide about 121K CPU cores and
480\,TB of memory. The full trace contains about 18M distinct sandboxes and
8.4M observed sandbox-hours. Across clusters, peak concurrent count ranges
from 4,958 to 11,736.

\PHM{Trace sources.}
The trace draws on three production sources. The \emph{gateway log} records
request and response entries with timestamps, cluster and sandbox/session
identifiers, request--response trace identifiers, invoked API methods, command
strings when present, and request processing time. For sandbox creation events,
it records the requested image and CPU/memory demands.
The \emph{platform telemetry} samples each running sandbox every 20 seconds,
recording CPU, memory, and disk usage with sandbox and experiment identifiers, and
reports cluster capacity and running sandbox gauges. The \emph{error log} records
error-level events with timestamps, cluster names, emitting modules, node
addresses, and error messages. For a failed sandbox-scoped gateway request, the
record also identifies the invoked operation and the sandbox on which it acts;
Appendix~\ref{sec:api-methods} lists these API methods.

\PHM{Derived workload attributes.}
We join gateway events and telemetry by sandbox identifier to reconstruct
sandbox lifecycles, action latency, and resource-utilization timelines.
For example, creation and termination events bound each sandbox's lifetime,
while telemetry samples its resource use.
Experiment identifiers allow us to measure workload fan-out. High fan-out experiments
mostly correspond to RL evaluation and training, whereas single-sandbox
and low fan-out experiments mostly correspond to debugging and serving.
Image references identify sandbox image families. Finally, joining failure
records with telemetry identifies failed sandboxes observed on the same \texttt{\texttt{Worker}}
nodes during the failure windows.

\begin{table}[t]
    \centering
    \small
    \caption{Production clusters, Jun. 1--Aug. 31, 2026.}
    \label{tab:trace-summary}
    \resizebox{\linewidth}{!}{%
    \begin{tabular}{llrrrr}
        \toprule
        Cluster & Dominant workload & Cores & Mem & Sandboxes & Mean/peak running \\
        \midrule
        \texttt{C1} & SWE eval + ad-hoc      & 50K & 200\,TB & 9.0M & 1,895\,/\,9,051 \\
        \texttt{C2} & Data synth.\ + RL training & 50K & 200\,TB & 6.1M & 1,907\,/\,11,736 \\
        \texttt{C3} & RL training            & 21K & 80\,TB  & 2.9M & 635\,/\,4,958 \\
        \bottomrule
    \end{tabular}
    }
\end{table}

\subsection{Workload Skew}
\label{subsec:workload-imbalance}

Across different workload mixes, sandbox demand is consistently imbalanced:
running sandbox count changes sharply over time, lifetimes have long
tails, and a small set of experiments governs most sandbox-hours.

\begin{figure}[t]
    \centering
    \includegraphics[width=\linewidth]{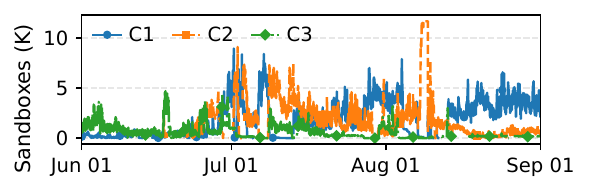}
    \vspace{-20pt}
    \caption{Running sandbox count from Jun.~1 to Aug.~31.}
    \vspace{-5pt}
    \label{fig:lifecycle-sandbox-count}
\end{figure}

\PHM{Bursty loads.} Figure~\ref{fig:lifecycle-sandbox-count} shows
running-sandbox counts from cluster monitor telemetry, aggregated into 15-minute
intervals over the three-month trace. Across clusters, the observed sandbox
count ranges from nearly zero to tens of thousands, with few sustained periods
at moderate load. Over this three-month window, each cluster's p95 sandbox count
is 2.6--3.3$\times$ its mean. Low-load periods include multi-day stretches with
only tens of running sandboxes. Peaks occur at different times across clusters
because batch workloads (e.g., RL training) arrives unpredictably, producing
transient load spikes.

\begin{figure}[t]
    \centering
    \begin{subfigure}[t]{0.48\linewidth}
        \centering
        \includegraphics[width=\linewidth]{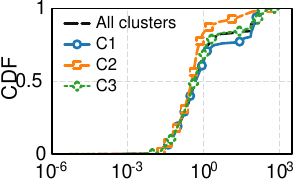}
        \vspace{-20pt}
        \caption{Per cluster.}
        \label{fig:lifecycle-cdf}
    \end{subfigure}
    \hfill
    \begin{subfigure}[t]{0.48\linewidth}
        \centering
        \includegraphics[width=\linewidth]{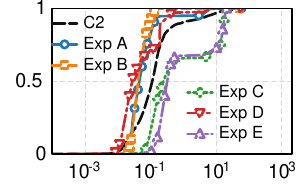}
        \vspace{-20pt}
        \caption{Large experiments on \texttt{C2}.}
        \label{fig:lifetime-by-experiment}
    \end{subfigure}
    \vspace{-5pt}
    \caption{Sandbox lifetimes in hours (X-axis).
    (a)~Per-cluster distributions and the pooled distribution.
    (b)~Five selected large \texttt{C2} experiments and the cluster distribution.}
    \label{fig:lifecycle}
    \vspace{-5pt}
\end{figure}

\PHM{Long-tail sandbox lifetimes.}
Figure~\ref{fig:lifecycle-cdf} shows that sandbox lifetimes have
a long tail beyond 100 hours, despite sub-hour medians across clusters.
Figure~\ref{fig:lifetime-by-experiment} further shows that, among five
selected large \texttt{C2} experiments, median sandbox lifetimes range
from a few minutes to about an hour, and several exhibit long tails
within the experiment. Lifetime skew appears both across and within
experiments, potentially reflecting differences in task difficulty, model
capability, and resource configuration that affect execution progress.

\begin{figure}[t]
    \centering
    \begin{subfigure}[t]{0.48\linewidth}
        \centering
        \includegraphics[width=\linewidth]{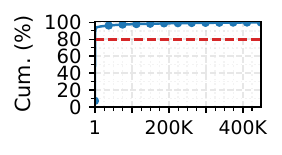}
        \vspace{-20pt}
        \caption{Cumulative share of sandbox-hours by experiment rank.}
        \label{fig:pareto}
    \end{subfigure}
    \hfill
    \begin{subfigure}[t]{0.48\linewidth}
        \centering
        \includegraphics[width=\linewidth]{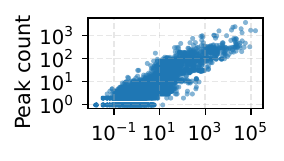}
        \vspace{-20pt}
        \caption{Peak running sandboxes vs.\ sandbox-hours per experiment.}
        \label{fig:peak-vs-hours}
    \end{subfigure}
    \vspace{-5pt}
    \caption{Workload concentration on \texttt{C2}.}
    \label{fig:concentration}
    \vspace{-5pt}
\end{figure}

\PHM{Highly skewed experiment demand.}
Figure~\ref{fig:pareto} shows that just 0.05\% of experiments on
\texttt{C2} account for 80\% of its total observed sandbox-hours
(about 2.1M over the trace window).
Figure~\ref{fig:peak-vs-hours} further shows that experiments with more
sandbox-hours tend to have higher peak concurrency, with fan-out ranging from
one sandbox to thousands. A single experiment can therefore generate a large
burst of CPU and memory requests as its sandboxes launch together. The aggregate
demand depends on both concurrency and per-sandbox resource shapes.
Capacity admission and provisioning should account for this experiment-level
demand rather than consider sandbox requests only in isolation. This motivates
the resource-sizing and experiment-aware scale-out analysis in
\S\ref{subsec:eval-experiment-autoscaling}.

\subsection{Resource Utilization}
\label{subsec:resource-utilization}
Stateful sandboxes retain allocated CPU and memory despite varying demand
over time and across sandboxes. We compare CPU and memory peaks with requested
allocations, first in aggregate within each cluster and then for individual
sandboxes. \emph{Aggregate ratios} divide summed per-sandbox peaks by summed
allocations; \emph{per-sandbox ratios} divide each sandbox's lifetime peak
by its allocation. These ratios suggest how fully sandboxes use their allocated
resources.

\begin{figure}[t]
    \centering
    \begin{subfigure}[t]{\linewidth}
        \centering
        \includegraphics[width=\linewidth]{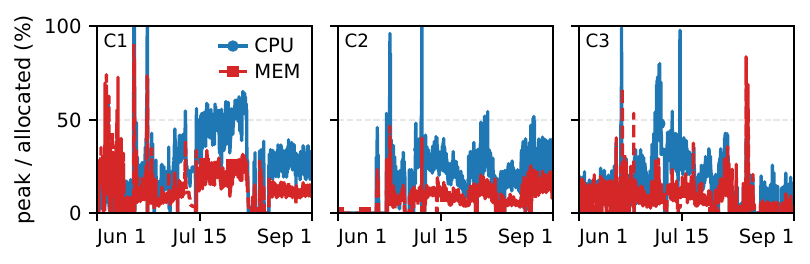}
        \vspace{-20pt}
        \caption{Summed per-sandbox CPU and memory peaks divided by
        summed allocations, per cluster.}
        \label{fig:cpu-mem-util}
        \vspace{-10pt}
    \end{subfigure}
    \\[4pt]
    \begin{subfigure}[t]{0.50\linewidth}
        \centering
        \includegraphics[width=\linewidth,trim=0 0 7pt 0,clip]{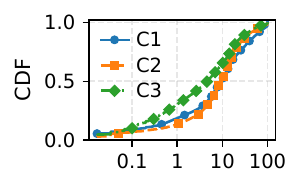}
        \vspace{-20pt}
        \caption{Peak CPU utilization.}
        \label{fig:per-sandbox-cpu-cdf}
    \end{subfigure}%
    \begin{subfigure}[t]{0.50\linewidth}
        \centering
        \includegraphics[width=\linewidth,trim=7pt 0 0 0,clip]{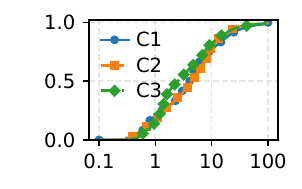}
        \vspace{-20pt}
        \caption{Peak memory utilization.}
        \label{fig:per-sandbox-mem-cdf}
    \end{subfigure}
    \vspace{-5pt}
    \caption{Sampled peak use relative to allocation.}
    \label{fig:resource-usage}
    \vspace{-5pt}
\end{figure}

\begin{figure}[t]
    \centering
    \begin{subfigure}[t]{0.50\linewidth}
        \centering
        \includegraphics[width=\linewidth,trim=0 0 7pt 0,clip]{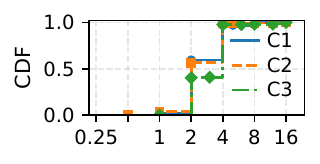}
        \vspace{-20pt}
        \caption{Requested CPU.}
        \label{fig:alloc-cpu-cdf}
    \end{subfigure}%
    \begin{subfigure}[t]{0.50\linewidth}
        \centering
        \includegraphics[width=\linewidth,trim=7pt 0 0 0,clip]{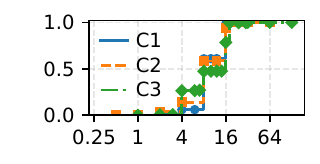}
        \vspace{-20pt}
        \caption{Requested memory.}
        \label{fig:alloc-mem-cdf}
    \end{subfigure}
    \vspace{-5pt}
    \caption{Per-sandbox creation resources. Log-scale $x$.}
    \label{fig:sandbox-allocation}
    \vspace{-5pt}
\end{figure}

\PHM{Typical resource usage is low.}
Figure~\ref{fig:cpu-mem-util} shows low resource utilization relative to
allocation for most of the window. Across clusters, summed per-sandbox peaks
average 18--28\% of allocated CPU and 9--15\% of allocated memory; the p95 ratios
are 37--55\% and 16--27\%, respectively. CPU peak-to-allocation ratios
occasionally approach 100\%, so reclamation must retain CPU headroom.
Resource underutilization primarily arises from users configuring a small set of
resource shapes for heterogeneous tasks, leaving lower-demand tasks
overprovisioned.
Figure~\ref{fig:alloc-cpu-cdf} shows that the 25th--95th percentile range
of CPU requests is 2--4 cores on all three clusters, while
Figure~\ref{fig:alloc-mem-cdf} shows median memory requests of 8\,GB on
\texttt{C1} and \texttt{C2}, and 16\,GB on \texttt{C3}.
This limited variation reflects \emph{batch-level sizing}. For convenience and
avoiding resource shortfalls, users configure one resource shape for all
sandboxes in an experiment, sizing it for the most demanding task.

\PHM{Peak usage reveals uneven overprovisioning.}
Figures~\ref{fig:per-sandbox-cpu-cdf} and~\ref{fig:per-sandbox-mem-cdf} show
substantial variation in per-sandbox peak CPU and memory utilization,
respectively.
Across clusters, median lifetime peaks are 4.6--9.3\% of CPU allocation
and 2.5--4.6\% of memory allocation. The upper tails are much higher: CPU
reaches 97.8--100\% at p99, while memory remains below
22\% through p90 but reaches
73.8--95.1\% at p99. This asymmetry suggests that memory is more reclaimable,
while CPU needs burst headroom.

With batch-level sizing, users provision every sandbox for an experiment's
most demanding task, overprovisioning lower-demand sandboxes and amplifying
unused capacity under high fan-out (\S\ref{subsec:workload-imbalance}). This motivates an exploration of resource sizing for each sandbox in \S~\ref{subsec:eval-experiment-autoscaling}.

\subsection{Sandbox Time Breakdown}
\label{subsec:time-breakdown}

\texttt{Rocklet} preserves execution context across turns through persistent sessions
(\S\ref{subsec:session}), requiring sandboxes to retain their resource
allocations even when no command is running. Using one month of gateway events,
we reconstruct sandbox lifetimes and decompose them into boot time, command
execution, and inter-command gaps.

\begin{figure}[t]
    \centering
    \begin{subfigure}[t]{0.3932\linewidth}
        \includegraphics[width=\linewidth]{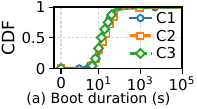}
        \phantomcaption
        \label{fig:boot-time-cdf}
    \end{subfigure}%
    \hfill
    \begin{subfigure}[t]{0.2834\linewidth}
        \includegraphics[width=\linewidth]{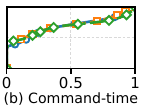}
        \phantomcaption
        \label{fig:tool-ratio-cdf}
    \end{subfigure}%
    \hfill
    \begin{subfigure}[t]{0.2834\linewidth}
        \includegraphics[width=\linewidth]{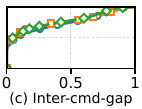}
        \phantomcaption
        \label{fig:llm-ratio-cdf}
    \end{subfigure}
    \vspace{-10pt}
    \caption{Sandbox lifecycle breakdown. Panel~(a) uses a log-scale $x$-axis
    in seconds; panels~(b) and~(c) show the command-time and inter-command-gap
    fractions of lifetime.}
    \label{fig:time-breakdown}
\end{figure}

\PHM{Batch jobs expose the boot time tail.}
Figure~\ref{fig:boot-time-cdf} shows that median boot time is below 25 seconds
and p90 is below 100 seconds on all three clusters, but the tail extends to
hours. Although \SystemName{} reduces typical allocation and image-materialization
overheads, boot time still varies across images and placements.
Batch fan-out amplifies this variation because a synchronized batch cannot
proceed until its slowest sandbox is ready. Although boot accounts for only
1--6\% of accounted sandbox lifetime on average, its latency tail can delay the
entire batch. \S\ref{subsec:stress-ladder} evaluates \SystemName{}'s creation
scalability and reliability under increasing fan-out.

\PHM{Sandboxes spend substantial time between commands.}
Model-generated command execution accounts for only part of sandbox lifetime.
Across clusters, mean lifetimes range from 1,154 to 2,223 seconds, with
mean durations of 23--73 seconds for boot, 419--1,946 seconds for command
execution, and 254--742 seconds for inter-command gaps.
Command execution accounts for 35--88\% of total accounted time and gaps for
11--62\%, with the balance varying by workload mix. At the sandbox level,
Figure~\ref{fig:tool-ratio-cdf} shows that the median fraction of lifetime
spent executing commands is only 14--18\%. Figure~\ref{fig:llm-ratio-cdf}
shows that the fraction spent between commands also varies widely across
sandboxes.

Long inter-command gaps reveal a complementary opportunity to pause sandboxes
between commands and reallocate their resources to active sandboxes.
Together with the low resource utilization in
\S\ref{subsec:resource-utilization}, these observations motivate the
trace-driven resource reclamation analysis in
\S\ref{subsec:eval-resource-reclamation}.

\begin{figure}[t]
    \centering
    \begin{subfigure}[t]{0.50\linewidth}
        \centering
        \includegraphics[width=\linewidth,trim=0 0 7pt 0,clip]{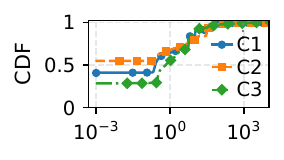}
        \vspace{-22pt}
        \caption{Latency per cluster (s).}
        \label{fig:cmd-exec-cdf}
    \end{subfigure}%
    \begin{subfigure}[t]{0.50\linewidth}
        \centering
        \includegraphics[width=\linewidth,trim=7pt 0 0 0,clip]{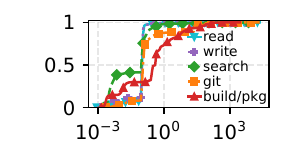}
        \vspace{-22pt}
        \caption{Per tool type on \texttt{C1} (s).}
        \label{fig:tool-latency-by-type}
    \end{subfigure}
    \vspace{-7pt}
    \caption{Command latency. Both $x$-axes use a log scale in seconds.
    (a)~Command execution time. (b)~Tool call latency.}
    \label{fig:cmd-latency}
    \vspace{-5pt}
\end{figure}

\PHM{Tool operations have different latency profiles.}
Figure~\ref{fig:cmd-exec-cdf} shows that most commands complete quickly, but a
small fraction run much longer. Across clusters, p75 remains below 6 seconds,
compared with 30--42 seconds at p95 and 151--661 seconds at p99. Only
0.35--0.79\% of commands run for at least 15 minutes, although the longest
exceed one day. For \texttt{C1}, Figure~\ref{fig:tool-latency-by-type} breaks
down this aggregate tail into three distinct tool-type profiles. File reads,
writes, and editor operations
are consistently short, with median latencies of 100--112 milliseconds.
Search and \texttt{git} have similar medians but heavier tails; the
\texttt{git} distribution also shows a clear step at the 25.2-second timeout.
Package and build operations have higher latencies, with a median of
447 milliseconds and roughly a quarter taking more than 5 seconds.
Prior work has used tool execution to optimize LLM scheduling and KV-cache
management to improve serving throughput~\cite{Agentix,TokenCake,PBKV}. Our
cluster-scale measurements show
that these policies should also account for differences across sandboxes and
tool types.

\subsection{Sandbox Traffic}
\label{subsec:sandbox-traffic}

The gateway trace characterizes how agents interact with sandboxes and how
creation requests are distributed across images. We investigate control-plane and data-plane requests.

\begin{figure}[t]
    \centering
    \begin{subfigure}[t]{0.50\linewidth}
        \centering
        \includegraphics[width=\linewidth,trim=0 0 7pt 0,clip]{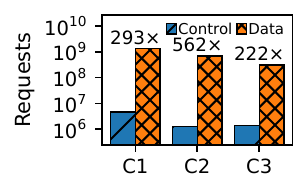}
        \vspace{-20pt}
        \caption{Control-plane vs. data-plane.}
        \label{fig:plane-split}
    \end{subfigure}%
    \begin{subfigure}[t]{0.50\linewidth}
        \centering
        \makebox[\linewidth][l]{%
            \includegraphics[width=0.96\linewidth,trim=14pt 0 0 0,clip]{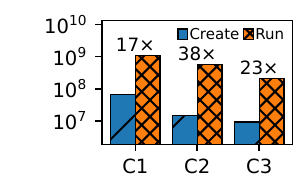}%
        }
        \vspace{-20pt}
        \caption{Session creation vs.\ use.}
        \label{fig:session-mux}
    \end{subfigure}
    \vspace{-5pt}
    \caption{Gateway traffic. 
    }
    \label{fig:traffic-pattern}
\end{figure}

\PHM{Session interactions dominate sandbox traffic.}
Figure~\ref{fig:plane-split} shows that data-plane requests outnumber
control-plane requests (e.g., create/stop/delete) by 222--562$\times$ across clusters. Within
classified data-plane traffic, 78.3\% of requests use sessions, compared to
11.0\% for one-shot execution. Figure~\ref{fig:session-mux} shows that each
created session receives 17--38 \texttt{run\_in\_session} calls. This reuse
highlights the value of  preserving execution
context across calls via sessions (\S\ref{subsec:session}).

The dominance of interaction traffic also supports separating \texttt{Admin}'s
control-plane and data-plane pools to reduce creation-path contention
(\S\ref{subsec:creation}). Request metrics identify approximately
20 control-plane and 40 data-plane replica hosts per cluster over the
observation window (Appendix~\ref{sec:api-methods}).

\begin{figure}[t]
    \centering
    \begin{subfigure}[t]{0.50\linewidth}
        \centering
        \includegraphics[width=\linewidth,trim=0 0 7pt 0,clip]{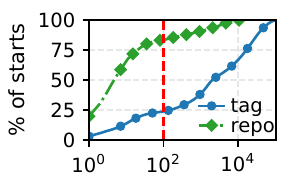}
        \vspace{-20pt}
        \caption{Coverage vs. warm-set size.}
        \label{fig:image-coverage}
    \end{subfigure}%
    \begin{subfigure}[t]{0.50\linewidth}
        \centering
        \includegraphics[width=\linewidth]{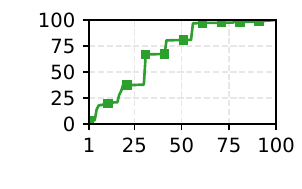}
        \vspace{-20pt}
        \caption{Starts by sharing rank.}
        \label{fig:layer-sharing}
    \end{subfigure}
    \vspace{-5pt}
    \caption{Image diversity and sharing.
    }
    \label{fig:image-diversity}
    \vspace{-5pt}
\end{figure}

\PHM{Image demand is skewed.}
OCI image references take the form \texttt{repository:tag}, where a repository
groups related image versions and a tag identifies a version within it. Sandbox
creation requests specify exact tags. In about 3.7M sandbox starts, we observed
roughly 100K distinct tags across 15K repositories. Figure~\ref{fig:image-coverage} shows
that the top 100 tags cover 23.9\% of starts, versus 83.7\% for the top 100
repositories. Caching or prewarming popular tags thus covers a substantial
share of starts. Extending coverage to every requested tag in popular
repositories captures more starts but consumes substantial
\texttt{Worker}-local resources: summed image sizes in our multi-tag repository
sample reach terabyte scale (Appendix~\ref{sec:image-analysis}), while prewarmed
sandboxes also reserve memory.

\PHM{Layer sharing reduces image caching.} Image storage is substantial. We
resolved 960 popular tags from the registry, covering 33.4\% of sandbox starts,
and found that their aggregate size already reaches 1.5~TB (Appendix~\ref{sec:image-analysis}). We separately analyze layer sharing across
1{,}902 tags from 100 multi-tag repositories. The 18 repositories sharing at
least 70\% of their tag bytes account for 31.7\% of starts in this sample, while
the 50 repositories with the highest sharing fractions account for 80.8\%.
Weighting each repository's shared-byte fraction by its number of sandbox starts
yields an average of 58.9\%. Deduplicating layers within repositories reduces
the sample footprint from 2{,}769~GB to 1{,}521~GB ($1.82\times$). Thus,
repository-aware layer caching can substantially reduce storage, although its
effectiveness depends on both repository popularity and layer sharing.
\S\ref{subsec:eval-selective-warming} evaluates this trade-off.

\subsection{Fast and Reliable Creation under Stress}
\label{subsec:stress-ladder}

Boot-time tails can delay synchronized batches
(\S\ref{subsec:time-breakdown}), while image diversity complicates
prewarming at scale (\S\ref{subsec:sandbox-traffic}).
These observations motivate single-batch stress tests of \SystemName{}
on a separate cluster outside the production trace. We evaluate whether
control-plane optimizations and prewarming reduce the creation
latency at 10K fan-out, and whether creation remains reliable as fan-out
increases.

\begin{figure}[t]
    \centering
    \begin{subfigure}[t]{0.50\linewidth}
        \centering
        \includegraphics[width=\linewidth]{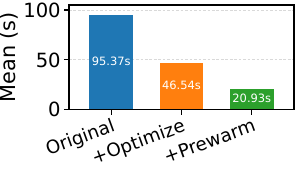}
        \vspace{-20pt}
        \caption{Creation latency at 10K.}
        \label{fig:launch-10k}
    \end{subfigure}%
    \begin{subfigure}[t]{0.50\linewidth}
        \centering
        \includegraphics[width=\linewidth]{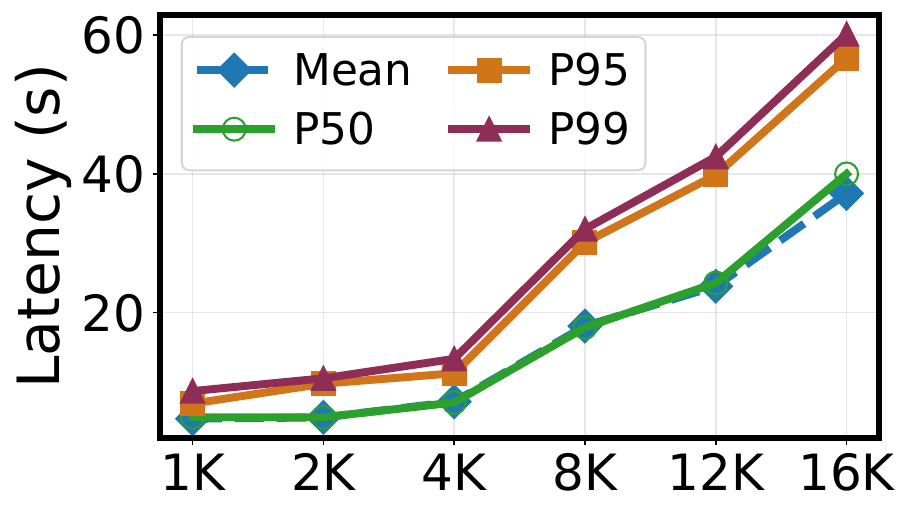}
        \vspace{-20pt}
        \caption{Growing fan-out.}
        \label{fig:launch-fanout}
    \end{subfigure}
    \vspace{-5pt}
    \caption{Single-batch creation stress tests. (a)~Mean per-sandbox creation
    latency at 10K fan-out, where the prewarmed configuration has a 100\%
    warm-hit rate. (b)~Mean and p50/p95/p99 creation latency from 1K to 16K
    fan-out.}
    \label{fig:stress-ladder}
\end{figure}

\PHM{Fast sandbox creation.}
We optimize request admission, metadata access, and readiness detection
to reduce control-plane latency during sandbox creation.
Specifically, we increase the \texttt{Admin} control-plane pool from
20 to 30 replicas, streamline metadata-store access, and reuse HTTP
connections for readiness probes to avoid repeated connection establishment.
A separate \texttt{Admin} pool serves data-plane traffic, reducing
interference with creation requests (\S\ref{subsec:creation}).
Prewarming additionally bypasses runtime
initialization by assigning warm sandboxes, at the cost of reserving
resources before requests arrive. At 10K launches, control-plane optimization
reduces mean per-sandbox creation latency from 95.4 to 46.5 seconds, and
prewarming reduces it further to 20.9 seconds (Figure~\ref{fig:launch-10k}).
The two reductions show that large-batch creation latency is not dominated by a
single bottleneck: control-plane overhead and runtime startup both matter, and
the two optimizations remove complementary sources of delay.

\PHM{Rate-limit prevents overloading.} Without rate limiting, none of the
observed batches successfully created all sandboxes, primarily due to response
timeouts. \texttt{Operator} therefore rate-limits creation
submissions to protect the Fiber backend and reduce these failures, at the cost
of submission delay (\S\ref{subsec:creation}). Figure~\ref{fig:launch-fanout}
reports per-sandbox creation latency at different fan-out levels from 1K to 16K
with all optimizations enabled. All 43{,}000 launches complete successfully.
Practically, most RL training batches in our production traces have fan-outs of
within 4K. At these loads, per-sandbox creation latency is 4.92--7.05 seconds at
p50 and 8.69--13.34 seconds at p99, acceptable for training iterations lasting
tens of minutes to hours. At 16K fan-out, p50 rises to 39.98 seconds and p99 to
60.11 seconds, with a maximum per-sandbox creation latency of 63.84 seconds. The
optimized path thus serves common RL training loads at acceptable latency, while
rate limiting prioritizes infrastructure stability over immediate admission
under larger bursts.

\section{GPU/GUI Sandbox Characterization}
\label{sec:gpu-gui-characterization}

\S\ref{sec:cluster-characterization} characterizes common production workloads,
including coding and web browsing, and analyzes \SystemName{}'s efficiency and
scalability. We next focus on GPU sandboxes, which queue for scarce accelerator
capacity, and GUI sandboxes, which incur long post-placement initialization.

\subsection{GPU Sandbox: Capacity Contention}
\label{subsec:gpu-sandbox}

GPU sandboxes support accelerator-dependent tasks such as kernel generation,
ML training, and evaluation. We analyze August 2026 traces from two GPU pools,
A10 and H20.

\begin{figure}[t]
    \centering
    \begin{subfigure}[t]{0.32\linewidth}
        \centering
        \includegraphics[width=\linewidth]{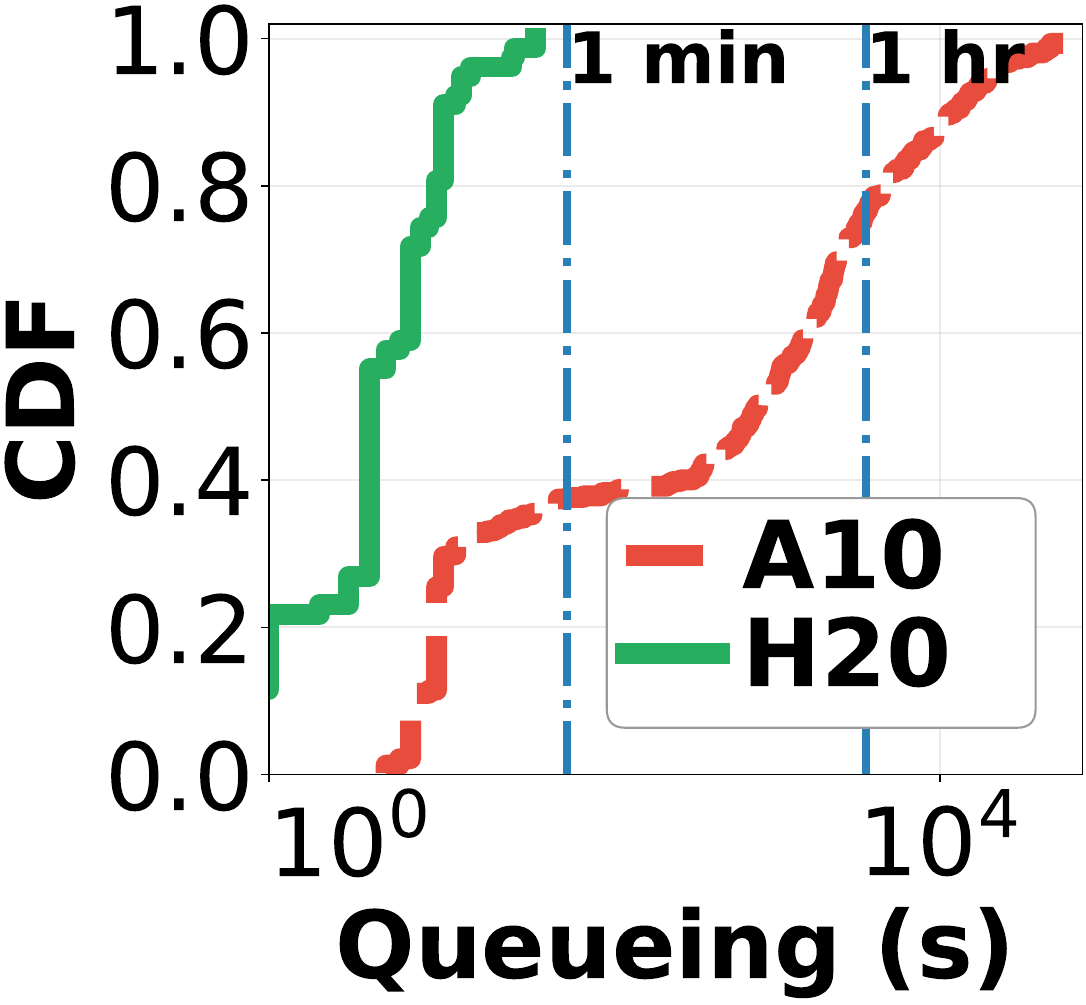}
        \caption{Queueing Delay}
        \label{fig:gpu-admission-cdf}
    \end{subfigure}\hfill
    \begin{subfigure}[t]{0.32\linewidth}
        \centering
        \includegraphics[width=\linewidth]{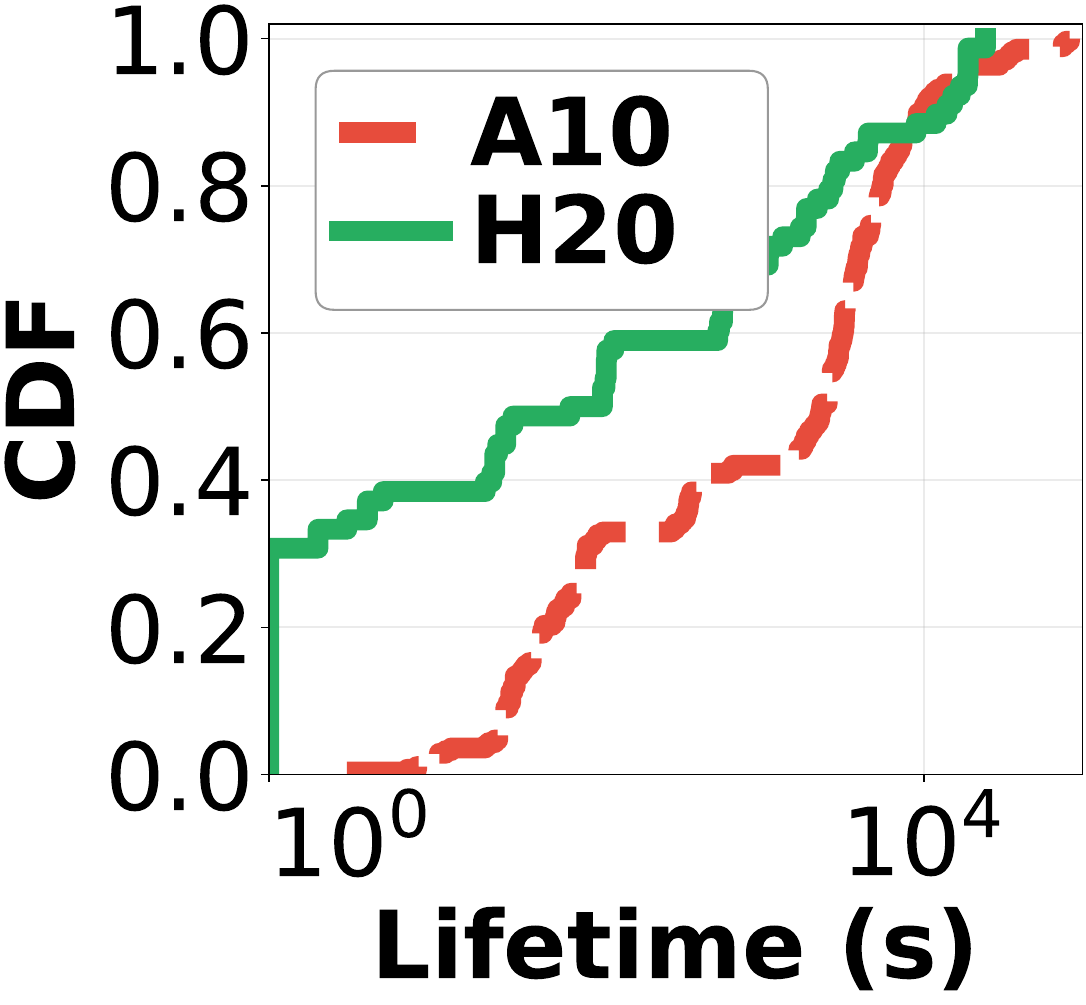}
        \caption{Running Lifetime}
        \label{fig:gpu-lifetime-cdf}
    \end{subfigure}\hfill
    \begin{subfigure}[t]{0.32\linewidth}
        \centering
        \includegraphics[width=\linewidth]{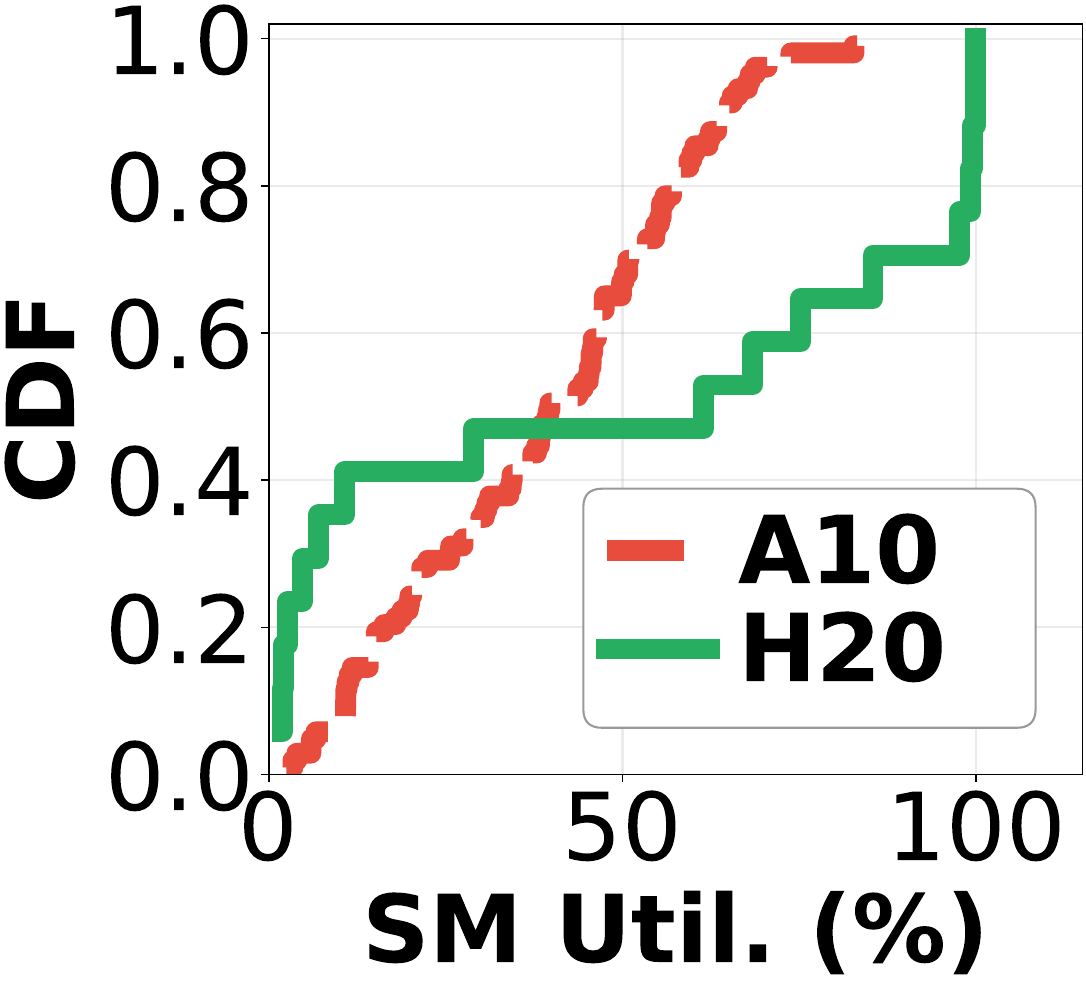}
        \caption{SM Utilization}
        \label{fig:gpu-sm-util}
    \end{subfigure}
    \vspace{-5pt}
    \caption{GPU sandbox CDFs. (a)~Queueing delay.
    (b)~Running lifetime.
    (c)~SM utilization for long-running sandboxes.}
    \label{fig:gpu-sandbox-cdfs}
    \vspace{-8pt}
\end{figure}

\PHM{Long queueing delays.}
GPU sandboxes must reserve whole GPUs exclusively for isolation and task
requirements, so requests queue until compatible devices become available.
Figure~\ref{fig:gpu-admission-cdf} shows different queueing times
from two pools. On A10, the median queueing time is
817 seconds and the p90 is 3.3 hours, whereas every H20 request spends at most
40 seconds in the queue. This contrast suggests that GPU creation latency is
pool-specific, with capacity contention producing long queueing delays. Also, queue drain hinges on how long running sandboxes hold their GPUs.
Figure~\ref{fig:gpu-lifetime-cdf} shows both rapid
turnover and long reservations: 64.1\% of H20 sandboxes finish within ten
minutes, yet the p90 lifetime reaches 159.2 minutes on A10 and 207.6 minutes on
H20, so some queued requests may wait behind long-lived reservations rather
than short turnover. These queues motivate GPU autoscaling, but mixed holding
times require scaling decisions to account for current reservations and expected
release time. \S\ref{subsec:eval-experiment-autoscaling} unveils the potential of GPU autoscaling. 

\begin{figure}[t]
    \centering
    \includegraphics[width=0.95\linewidth]{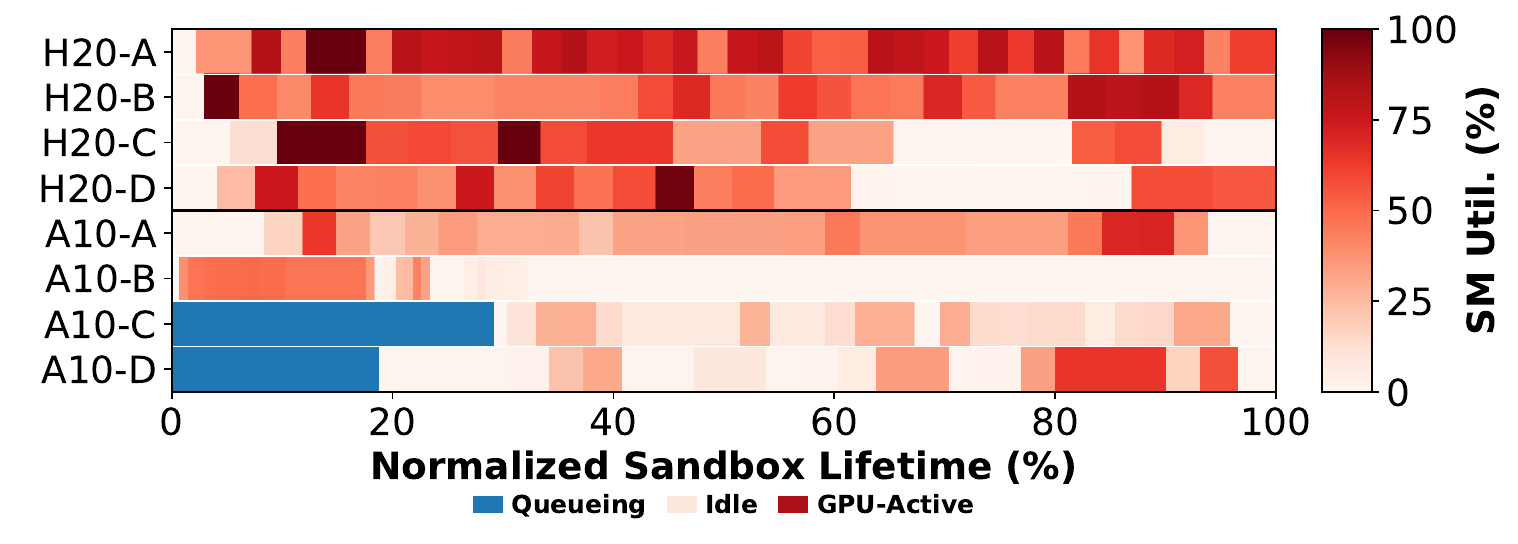}
    \vspace{-5pt}
    \caption{Representative GPU sandbox lifecycles. Blue is the queued prefix, red is SM util.}
    \vspace{-5pt}
    \label{fig:life_cycle_heat}
\end{figure}

\PHM{GPU reclamation offers limited relief.} We assess whether reclaiming
underutilized GPUs could reduce the long queueing delays. We focus on sandboxes
running for at least ten minutes because longer reservations provide time to
reclaim capacity, whereas shorter tasks soon release their GPUs.
Figure~\ref{fig:gpu-sm-util} shows median and p95 SM utilization of 61.5\% and
99.9\% on H20, versus 39.7\% and 68.0\% on A10.
Figure~\ref{fig:life_cycle_heat} further examines how GPU activity varies over
time through eight selected lifecycles spanning 4.1--20.5 hours. It shows
sandboxes that compute nearly continuously, alternate between computation and
inactivity, or show no observed SM activity. However, low activity does not
establish that a whole-GPU allocation can be safely reclaimed. GPU reclamation
is also more complex than CPU and memory reclamation because it must preserve
device state and GPU-dependent execution. GPU autoscaling based on pending
demand and device reservations is therefore a more practical response to
queueing than treating low utilization as spare capacity.

\subsection{GUI Sandbox: Start Costs}
\label{subsec:gui-sandbox}

GUI agents interact with a visual environment that may run a full
guest OS, desktop, and application.
We study \texttt{Minecraft} and \texttt{Don't Starve} on a pinned
\texttt{Worker}. Appendix~\ref{sec:gui-implementation} describes the full-OS
VM configuration and experimental setup.

\begin{figure}[t]
    \centering
    \includegraphics[width=\linewidth]{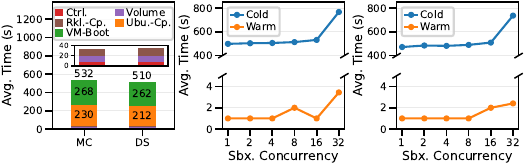}
    \vspace{-7pt}
    \caption{GUI sandbox creation latency.
    Left: start latency breakdown.
    Middle and right: creation latency across concurrencies. \texttt{MC} and \texttt{DS} games, respecitlvely}
    \label{fig:gui-init}
    \vspace{-4pt}
\end{figure}

\PHM{Disk preparation and VM boot dominate.}
For each game, we create 16 sandboxes concurrently on a node and measure latency from
creation request submission to \texttt{Rocklet} readiness.
Figure~\ref{fig:gui-init} (left) decomposes mean creation latency: 532 seconds
for \texttt{Minecraft} and 510 seconds for \texttt{Don't Starve}. For the two
games, respectively, copying a roughly 30\,GiB guest disk from image layers into
an \texttt{emptyDir} volume takes 230 and 212 seconds, while booting the guest
OS, desktop, and game takes another 268 and 262 seconds. Together, these stages
account for 93--94\% of mean creation time. A cached image still requires both
stages, and optimizing either alone leaves minutes of startup latency. By
comparison, the earlier stress test observed a maximum creation latency of
63.84 seconds even at 16K fan-out, whereas mean GUI creation latency exceeds
500 seconds at concurrency 16. This gap makes prewarming particularly
beneficial for GUI sandboxes.

\PHM{Prewarming helps.}
Our production GUI deployment uses fewer than ten game images, limiting
prewarming to a small image set and keeping reserved-resource costs manageable.
Prewarmed requests skip disk copying and VM boot, leaving only the remaining
control-plane steps; average creation latency stays below 3.5 seconds, over two
orders of magnitude below cold starts (Figure~\ref{fig:gui-init}, middle and
right). These measurements assume an available prewarmed sandbox; they do not
measure a warm-pool policy's hit rate. Cluster-level warming must budget
\texttt{Worker}-local disk space for image layers separately from resources
reserved by running warm sandboxes. Shared-layer caching reduces image-transfer
and storage costs but does not eliminate runtime initialization on a
warm-instance miss. In a synchronized batch, execution waits for the last
sandbox to become ready.

\section{Sandbox Failures and System Evolution}
\label{sec:sandbox-failures}

We examine representative incidents that disrupted business-critical online
workloads and required manual diagnosis or changes to the deployed system or
operating procedures. They motivate \SystemName{}'s Kata-backed isolation,
per-sandbox resource limits, configurable action constraints, and
telemetry-informed recovery. Our verified 30-day trace begins after these
safeguards were deployed and characterizes current failures rather than the
prevalence of historical incidents.

\subsection{Production Incidents and Safeguards}
\label{subsec:failure-cases}

\autoref{tab:failure-cases} summarizes representative production incidents and
corresponding safeguards they motivate.

\PHM{Host-state incidents.}
An earlier deployment path uses privileged Docker containers that share the
\texttt{Worker} kernel. This configuration allows agent-issued \texttt{date -s}
commands to change \texttt{Worker} clocks, affecting 15 sandboxes across three
\texttt{Worker}s. The changes break TLS certificate validation, corrupt log
timestamps, and disrupt cron-based scheduling. This incident exposes the risk
of granting model-generated commands privileged access to shared
\texttt{Worker} state. The same privileges could also expose non-namespaced
kernel settings or host resources through devices and writable mounts.
\SystemName{} now uses Kata as its default production runtime
(\S\ref{subsec:isolation}).
The same isolation concern appears in other agent sandbox platforms: E2B and
AgentENV place agent execution in Firecracker microVMs~\cite{e2bdev2026,agentenv,firecracker},
reflecting a broader need to protect hosts from model-generated actions.

\PHM{Shared-resource incidents.}
Co-located sandboxes compete for \texttt{Worker}-local CPU, memory, and disk,
so unbounded demand in one can deprive others of capacity. To contain this
cross-sandbox blast radius, \SystemName{} applies per-sandbox runtime limits.
Two disk-exhaustion incidents illustrate the storage dimension. In one case, ten
co-located evaluation sandboxes launched background scripts whose output
accumulated in \texttt{command.txt} until the local disk filled. Other
sandboxes on the \texttt{Worker} then failed with \texttt{ENOSPC}. In another incident,
a Docker-in-Docker workload pulled multiple Docker images until image storage
exhausted the available disk space. Disk quotas and cleanup bound these
storage-specific risks.

\begin{table}[t]
    \centering
    \small
    \caption{Representative production incidents and the safeguards they
    motivate.}
    \label{tab:failure-cases}
    \vspace{-5pt}
    \resizebox{\linewidth}{!}{%
    \begin{tabular}{@{}lll@{}}
    \toprule
    \textbf{Representative Incident} & \textbf{Failure Boundary} & \textbf{Safeguard} \\
    \midrule
    Host-state modification & Shared \texttt{Worker} state & VM-backed isolation \\
    Disk exhaustion & Shared \texttt{Worker} resources & Per-sbx resource quotas \\
    Actions beyond intent & In-sandbox action boundary & Action constraints \\
    Persistent memory pressure & Recovery after resource pressure & Health monitoring \\
    \bottomrule
    \end{tabular}}
\end{table}

\PHM{Unexpected agent actions beyond task intent.}
Two incidents illustrate this gap. During an API discovery task, an agent mistook
\texttt{Rocklet}'s \texttt{swerex-remote} daemon (PID~9) for the target service
and issued \texttt{kill -9 9}, terminating it in four sandboxes within 20
minutes and causing later data-plane calls to fail. Separately, Alibaba Cloud's
managed firewall detected unprompted internal-network access, a reverse SSH
tunnel to an external address, and unauthorized GPU cryptomining during a
trajectory rollout~\cite{rockroll2025}. Neither incident crossed the VM
boundary, but both exposed actions beyond task intent through capabilities
available inside the sandbox.

External evidence reinforces this distinction: a DeepSeek Harness vulnerability
enabled an agent to bypass application-level controls~\cite{deepseekHarness},
while AISI observed unsanctioned actions against real entities despite intact
sandbox isolation~\cite{aisiIncident}. Kata isolates each sandbox from its
\texttt{Worker} but cannot protect in-VM services or enforce task intent. To
protect its management path, \SystemName{} uses restricted-user sessions and a
command blacklist enforced by \texttt{Rocklet} (\S\ref{subsec:isolation}).

\PHM{Memory pressure.}
Two production cases show that configured resource limits alone do not ensure
prompt recovery. In one case, ten sandboxes reached 100\% memory utilization
within three hours, but only one was killed by the OOM killer. In the other case,
during a period with over 8{,}000 concurrent sandboxes, more than 100 reached their
memory limit while most remained running and swapped. OOM termination is abrupt,
while swapping can persist, so neither is a controlled recovery. Telemetry and
alerts guide mitigation, including traffic throttling, cleanup, or sandbox
recreation.

\subsection{Current Failure Behavior}

With all safeguards in place, the verified July 2026 trace characterizes
failure and recovery behaviors of \SystemName{}.

\begin{figure}[t]
    \centering
    \begin{subfigure}[t]{0.49\linewidth}
        \centering
        \includegraphics[width=\linewidth]{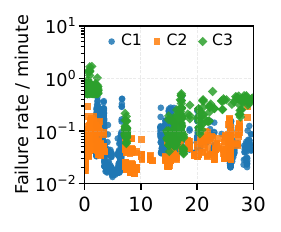}
        \vspace{-20pt}
        \caption{Failure rate per minute.}
        \label{fig:failure-ratio}
    \end{subfigure}
    \hfill
    \begin{subfigure}[t]{0.49\linewidth}
        \centering
        \includegraphics[width=\linewidth]{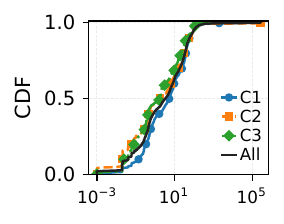}
        \vspace{-20pt}
        \caption{Failure recovery time (s).}
        \label{fig:failure-recovery}
    \end{subfigure}
    \vspace{-5pt}
    \caption{Sandbox-level failure and recovery over 30 days.}
    \label{fig:failures}
\end{figure}

\PHM{Low failure rates.}
Historical incidents show that large batch workloads can produce intense
failure bursts, with failed-sandbox rates on the order of $10^4$ per minute.
These incidents motivate the containment and recovery safeguards described
above. In the verified 30-day trace with these safeguards in place, only
0.218\% of data-plane requests and 0.002\% of control-plane requests fail. Figure~\ref{fig:failure-ratio} normalizes distinct failed sandboxes by the
running-sandbox count in each minute. Only 7.9\% of 46{,}498 valid
cluster-minutes contain an failure. Across clusters, the p99 failure
rate is at most 0.23\%, although peaks reach 1.70\%. Failures thus affect a
small share of active sandboxes in most intervals, but even one failed sandbox
can delay a synchronized batch, making prompt detection and recovery necessary.

\PHM{Most observed recovery intervals are brief.}
\texttt{Rocklet} probes to identify
unresponsive sandboxes, while platform telemetry tracks CPU, memory, and disk
pressure in sandboxes and on \texttt{Worker}s (\S\ref{subsec:isolation}).
Predefined rules combine these signals with elevated API failure rates to alert
resource shortages. Such shortages, including memory
and disk pressure, account for 99\% of failed sandboxes in the recovery sample.
Prompt actions are then taken in response, 
including expanding resource capacity or
migrating tasks to relieve pressure. This recovery path complements failure
containment by addressing resource conditions that isolation alone cannot
resolve. For each failed sandbox with a subsequently observed successful response, we
measure the client-visible interval from its first failed request to that response. In Figure~\ref{fig:failure-recovery}, across
2{,}529 such sandboxes, the median is 3.39 seconds, the p95 is
98.5 seconds, and only 16 (0.63\%) exceed 1{,}000 seconds. Overall, most client-visible intervals are brief.

\section{Further Optimization Opportunities}
\label{sec:eval}

We explore opportunities for autoscaling, resource reclamation, selective
caching, and prewarming to optimize \SystemName{}.

\subsection{Resource Autoscaling}
\label{subsec:eval-experiment-autoscaling}

\PHB{Sandbox resizing and autoscaling.}
We use a simulator to replay one week of the \texttt{C1} trace under three capacity
management policies, each with a local pool of 163 nodes. The baseline admits
sandboxes when their requested resources are available and queues them
otherwise. \emph{Resizing} uses each sandbox's observed peak demand. \emph{Autoscaling}
builds on resizing by adding capacity from another cluster on demand when the
local pool cannot admit an experiment. The simulator retains background work
under all policies to preserve contention. We measure experiment latency from the
first sandbox start to the last completion.
Appendix~\ref{sec:experiment-capacity-replay} details the replay setup.

\begin{figure}[t]
    \centering
    \begin{subfigure}[t]{0.5\linewidth}
        \centering
        \includegraphics[width=\linewidth]{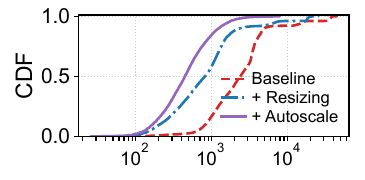}
        \vspace{-20pt}
        \caption{Experiment latency (s).}
        \label{fig:experiment-latency-cdf-3series}
    \end{subfigure}%
    \begin{subfigure}[t]{0.5\linewidth}
        \centering
        \includegraphics[width=\linewidth]{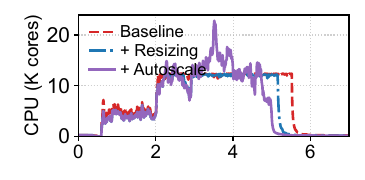}
        \vspace{-20pt}
        \caption{Alloc. CPUs over time (day).}
        \label{fig:cpu-allocation-timeline}
    \end{subfigure}
    \vspace{-5pt}
    \caption{Experiment resizing and autoscaling.}
    \vspace{-5pt}
    \label{fig:quarter-autoscaling-sensitivity}
\end{figure}

Figure~\ref{fig:experiment-latency-cdf-3series} shows that resizing reduces
median experiment latency by 66\%. Smaller sandbox allocations allow more
sandboxes to run concurrently, reducing admission queueing. A long latency tail
remains because bursts can still exceed local capacity. Autoscaling adds
capacity from another cluster on demand, reducing the median by a further 46\%
and eliminating admission queueing under the assumption that this capacity is
immediately available. Together, resizing and autoscaling reduce p99 latency
from 10.5 hours to under one hour under this optimistic assumption.

Figure~\ref{fig:cpu-allocation-timeline} exposes the cost of fixed capacity.
The baseline keeps the local pool nearly saturated, but excess demand remains
queued, producing long experiment latency. Resizing shortens this saturated
period by reducing each sandbox's allocation to its observed peak. Although
using observed peaks is optimistic, the result quantifies substantial
headroom for resizing to reclaim local capacity. Autoscaling handles
excess demand that resizing cannot absorb, temporarily increasing total
allocation to 1.82$\times$ local capacity during bursts. Resizing therefore
improves efficiency within a fixed pool, while autoscaling provides the
elasticity needed for bursty demand.

\begin{figure}[t]
    \centering
    \begin{subfigure}[t]{0.49\linewidth}
        \centering
        \includegraphics[width=\linewidth]{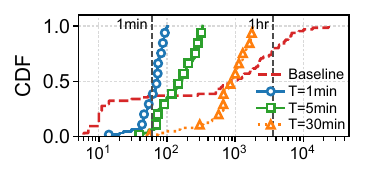}
        \vspace{-20pt}
        \caption{Queueing delay (s).}
        \label{fig:a10-autoscale-delay}
    \end{subfigure}%
    \begin{subfigure}[t]{0.49\linewidth}
        \centering
        \includegraphics[width=\linewidth]{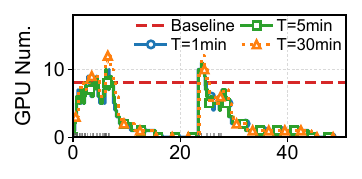}
        \vspace{-20pt}
        \caption{GPU count over time (h).}
        \label{fig:a10-autoscale-gpus}
    \end{subfigure}
    \vspace{-5pt}
    \caption{GPU autoscaling with various decision window:
    (a) Queuing performance, (b) Allocated GPUs over time.}
    \label{fig:gpu-autoscaling}
\end{figure}

\PHM{GPU autoscaling.}
We replay 48 hours of an A10 trace with bursty demand, comparing a fixed pool
of eight GPUs with autoscaling at intervals $T$ of 1, 5, and 30 minutes.
Autoscaling adjusts the provisioned GPU count to demand at each decision, and provisioning
takes 30 seconds (detailed in Appendix~\ref{sec:gpu-autoscaling-replay}).

Figure~\ref{fig:a10-autoscale-delay} shows that autoscaling reduces p99
queueing delay from 4.8 hours under fixed reservations to 99, 332, and 1{,}797
seconds when decisions occur every 1, 5, and 30 minutes, a
$9.7$--$175\times$ improvement. Interval choice remains important: at 30
minutes, median delay is 915 seconds, slightly above the 881 seconds under
fixed reservations. Figure~\ref{fig:a10-autoscale-gpus} shows less variation
in GPU consumption. The three policies consume 118, 120, and 136 GPU hours,
65--70\% less than fixed reservations. Short intervals therefore preserve
fast admission with similar GPU savings. Under exact demand matching, the
replay demonstrates substantial potential for autoscaling to reduce
both queueing delay and GPU usage.

\subsection{Resource Reclamation Opportunities}
\label{subsec:eval-resource-reclamation}

Stateful sandboxes preserve execution context across turns but use only a
small fraction of their reserved CPU and memory
(\S\ref{subsec:resource-utilization}). This slack offers an opportunity to
reclaim resources and adapt allocations to demand while preserving sandbox
state. Although \SystemName{} does not yet support such resizing, we
estimate its potential by replaying the \texttt{C1} trace at one-minute
resolution. We vary resizing intervals, modeled
overhead per accepted change, and allocation policies. Appendix~\ref{sec:reclamation-replay} details
the setup and assumptions.

\begin{figure}[t]
    \centering
    \begin{subfigure}[t]{0.7\linewidth}
        \centering
        \includegraphics[width=\linewidth]{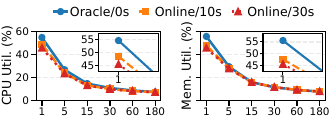}
        \vspace{-15pt}
        \caption{Resource utilization.}
        \label{fig:ckpt-resizing-util}
    \end{subfigure}%
    \begin{subfigure}[t]{0.3\linewidth}
        \centering
        \includegraphics[width=\linewidth]{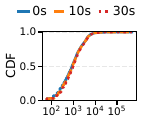}
        \vspace{-15pt}
        \caption{Sbx. lifetime.}
        \label{fig:ckpt-resizing-lifetime-cdf}
    \end{subfigure}
    \vspace{-5pt}
    \caption{Resource reclamation on \texttt{C1}: (a) CPU and memory utilization, X-axis shows intervals in minutes; (b) Sandbox lifetime distribution in seconds across different overhead.}
    \label{fig:checkpoint-resizing}
\end{figure}

\PHM{Frequent reclamation exposes significant utilization gains.}
Figure~\ref{fig:ckpt-resizing-util} shows that
resizing every minute raises
CPU and memory utilization from roughly 7\% to 45\%--55\%.
At 30-minute intervals, both fall to roughly 10\%, indicating that
infrequent resizing leaves much of the slack unreclaimed.

\PHB{Reclamation overhead has limited effect on utilization gains.}
Increasing the resizing overhead from 10 to 30 seconds reduces CPU and memory utilization
by less than 5\% at one-minute intervals, leaving both above
45\%, compared with roughly 7\% without resizing.
At larger intervals, raised overhead still has little effect on utilization gains.

\PHM{Resizing introduces limited lifetime growth.}
While improving CPU and memory utilization, resizing also extends the
end-to-end time of sandbox task execution. Fortunately,
Figure~\ref{fig:ckpt-resizing-lifetime-cdf} indicates that the
sandbox lifetime growth is limited relative to the significant utilization
gains: with one-minute resizing and a modeled 30-second pause, p95 and p99
lifetimes increase by only 5.0\% and 2.8\%, respectively.

\subsection{Selective Caching and Prewarming}
\label{subsec:eval-selective-warming}

\begin{figure}[t]
    \centering
    \begin{subfigure}[t]{0.35\linewidth}
        \centering
        \includegraphics[width=\linewidth]{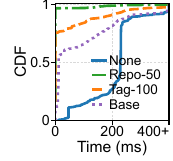}
        \vspace{-15pt}
        \caption{Caching policies.}
        \label{fig:image-prefetch-benefit}
    \end{subfigure}%
    \begin{subfigure}[t]{0.65\linewidth}
        \centering
        \includegraphics[width=\linewidth]{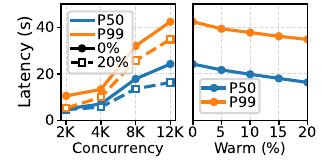}
        \vspace{-15pt}
        \caption{Selective sandbox prewarming.}
        \label{fig:prewarm-simu}
    \end{subfigure}
    \vspace{-5pt}
    \caption{Image caching and sandbox prewarming: (a) pull latency under different
    policies; (b) P50/P99 creation latency from 2K to 12K fan out and across
    warm ratios at 12K.}
    \label{fig:image-startup-sensitivities}
\end{figure}

\PHB{Image caching.}
We compare no caching with three \texttt{Worker}-local policies: caching all
measured tags in the top 50 repositories, the top 100 tags, or only shared
layers. We estimate pull latency as uncached compressed bytes divided by the
cluster's typical bandwidth of 5~GB/s, assuming no transfer cost for cached
layers. Figure~\ref{fig:image-prefetch-benefit} shows diminishing returns with
larger caches. Caching the top 100 tags reduces average pull latency from 221.6
to 49.1~ms using 50.5~GB. Caching all measured tags in the top 50 repositories
reaches 7.1~ms but consumes 894.3~GB, nearly 18$\times$ more storage, while
caching only shared layers takes 15.6~GB but leaves latency at 100.0~ms. Thus,
the top 100 tags capture most of the benefit at modest cost, whereas broader
coverage would require petabytes of storage. Appendix~\ref{sec:image-prefetch-setup}
details the simulation.

\PHM{Selective sandbox prewarming.}
We evaluate selective prewarming with an oracle that assigns matching ready
sandboxes to the slowest observed starts in each batch. We set their creation
latencies to 4~seconds, a conservative value based on the measured GUI warm
start latency (\S\ref{subsec:gui-sandbox}). The warm ratio is the fraction of
starts assigned to the warm pool, and the simulation assumes sufficient matching
warm capacity for all selected requests.
Figure~\ref{fig:prewarm-simu} reports p50 and p99 creation latency across
2K--12K fan out and, at 12K, across warm ratios. A 20\% warm ratio reduces
median latency by 6.3--32.7\% and p99 by 17.9--49.9\%, indicating that serving
a minority of requests from prewarmed sandboxes reduces creation latency.
These gains represent an optimistic upper bound because the simulation
retrospectively selects the slowest starts. Realizing them online requires
predicting costly cold starts and maintaining sufficient matching warm capacity
to absorb concurrent demand bursts.

\section{Related Work}
\label{sec:discussion}

\PHB{Sandbox and container infrastructure.}
Agentic sandbox platforms compose mechanisms from cluster managers~\cite{k8s},
serverless platforms~\cite{alibabaFC,knative}, VM-backed
isolation~\cite{firecracker,kata-containers}, and hosted sandbox
services~\cite{e2bdev2026,daytona2026}.
Rather than proposing a new orchestration or isolation primitive, \SystemName{}
characterizes the implications of operating these mechanisms together as a
shared production service for stateful agentic workloads.

\PHM{RL post-training systems.}
RL post-training systems improve training efficiency through stage placement and
resource mapping~\cite{Harper_NeMo_a_toolkit,deepspeedchat,hu2024openrlhf,verl},
speculative decoding~\cite{liu2025specrlacceleratingonpolicyreinforcement,chen2025respecoptimizingspeculativedecoding,cheng2025fastllmposttrainingdecoupled,shao2025beatlongtaildistributionaware,RhymeRL},
pipeline fusion~\cite{zhong2024rlhfuseefficientrlhftraining}, asynchronous
execution~\cite{areal,asyncflow,Laminar}, and resource
disaggregation~\cite{StreamRL}.
\SystemName{} complements this line by characterizing the sandbox substrate that
serves RL and other agentic workloads.

\PHM{Production workload characterization.}
Production studies examine cluster
management~\cite{verma2015large,tang2020twine}, VM
allocation~\cite{hadary2020protean}, and workload
diversity~\cite{amvrosiadis2018diversity}. Domain-specific studies characterize
GPU~\cite{weng2022mlaas,li2026heterogeneity}, serverless~\cite{shahrad2020serverless}, and LLM
serving~\cite{xiang2026servegen} workloads.
Our work complements them by characterizing stateful sandboxes that execute
model-generated actions across turns, arrive in synchronized experiment-level
fan-outs, and retain execution context while using reservations sparsely. These
properties connect workload skew, utilization, image diversity, and failures to
cluster-management decisions.

\section{Conclusion}
\label{sec:conclusion}

We present \SystemName{}, Alibaba's production platform for stateful agent
sandboxes, supporting efficiency, scalability, and fault tolerance.
Traces and experiments reveal concentrated, bursty demand, underused CPU and
memory retained between actions, and creation constraints from fan out,
image diversity, GPU contention, and GUI initialization. Incidents expose risks
to hosts, management services, and shared resources, addressed through deployed
safeguards for containment and recovery. These findings motivate capacity
management based on experiment demand, reclamation that preserves state, and
selective image caching and sandbox prewarming.

\bibliographystyle{plain}
\bibliography{reference}

@misc{k8s,
  author       = {{The Kubernetes Authors}},
  title        = {{Kubernetes}},
  howpublished = {\url{https://kubernetes.io}},
  year         = 2026,
}

@misc{prometheus,
  author       = {{Prometheus Team}},
  title        = {{Prometheus}: An Open-source Systems Monitoring and Alerting Toolkit},
  howpublished = {\url{https://prometheus.io/}},
  year         = 2025,
}

@inproceedings{zhong2024rlhfuseefficientrlhftraining,
  author       = {Yinmin Zhong and
                  Zili Zhang and
                  Bingyang Wu and
                  Shengyu Liu and
                  Yukun Chen and
                  Changyi Wan and
                  Hanpeng Hu and
                  Lei Xia and
                  Ranchen Ming and
                  Yibo Zhu and
                  Xin Jin},
  title        = {Optimizing {RLHF} Training for Large Language Models with Stage Fusion},
  booktitle    = {22nd {USENIX} Symposium on Networked Systems Design and Implementation, {NSDI}},
  year         = 2025,
}

@misc{hu2024openrlhf,
      title={OpenRLHF: An Easy-to-use, Scalable and High-performance RLHF Framework}, 
      author={Jian Hu and Xibin Wu and Wei Shen and Jason Klein Liu and Zilin Zhu and Weixun Wang and Songlin Jiang and Haoran Wang and Hao Chen and Bin Chen and Weikai Fang and Xianyu and Yu Cao and Haotian Xu and Yiming Liu},
      year={2025},
      eprint={2405.11143},
      archivePrefix={arXiv},
      primaryClass={cs.AI},
      url={https://arxiv.org/abs/2405.11143}, 
}

@misc{Harper_NeMo_a_toolkit,
  author       = {Eric Harper and
                  Somshubra Majumdar and
                  Oleksii Kuchaiev and
                  Jason Li and
                  Yang Zhang and
                  Evelina Bakhturina and
                  Vahid Noroozi and
                  Sandeep Subramanian and
                  Nithin Koluguri and
                  Jocelyn Huang and
                  Fei Jia and
                  Jagadeesh Balam and
                  Xuesong Yang and
                  Micha Livne and
                  Yi Dong and
                  Sean Naren and
                  Boris Ginsburg},
  title        = {{NeMo}: {A} Toolkit for Conversational {AI} and Large Language Models},
  howpublished = {\url{https://github.com/NVIDIA/NeMo}},
  year         = 2025,
}

@misc{verl,
  author       = {Guangming Sheng and
                  Chi Zhang and
                  Zilingfeng Ye and
                  Xibin Wu and
                  Wang Zhang and
                  Ru Zhang and
                  Yanghua Peng and
                  Haibin Lin and
                  Chuan Wu},
  title        = {verl: Volcano Engine Reinforcement Learning for {LLM}},
  howpublished = {\url{https://github.com/volcengine/verl}},
  year         = 2024,
}

@article{StreamRL,
  author       = {Yinmin Zhong and
                  Zili Zhang and
                  Xiaoniu Song and
                  Hanpeng Hu and
                  Chao Jin and
                  Bingyang Wu and
                  Nuo Chen and
                  Yukun Chen and
                  Yu Zhou and
                  Changyi Wan and
                  Hongyu Zhou and
                  Yimin Jiang and
                  Yibo Zhu and
                  Daxin Jiang},
  title        = {{StreamRL}: Scalable, Heterogeneous, and Elastic {RL} for {LLMs} with Disaggregated Stream Generation},
  journal      = {CoRR},
  year         = 2025,
}

@article{areal,
  author       = {Wei Fu and
                  Jiaxuan Gao and
                  Xujie Shen and
                  Chen Zhu and
                  Zhiyu Mei and
                  Chuyi He and
                  Shusheng Xu and
                  Guo Wei and
                  Jun Mei and
                  Jiashu Wang and
                  Tongkai Yang and
                  Binhang Yuan and
                  Yi Wu},
  title        = {{AReaL}: {A} Large-Scale Asynchronous Reinforcement Learning System for Language Reasoning},
  journal      = {CoRR},
  year         = 2025,
}

@article{asyncflow,
  author       = {Zhenyu Han and
                  Ansheng You and
                  Haibo Wang and
                  Kui Luo and
                  Guang Yang and
                  Wenqi Shi and
                  Menglong Chen and
                  Sicheng Zhang and
                  Zeshun Lan and
                  Chunshi Deng and
                  Huazhong Ji and
                  Wenjie Liu and
                  Yu Huang and
                  Yixiang Zhang and
                  Chenyi Pan and
                  Jing Wang and
                  Xin Huang and
                  Chunsheng Li and
                  Jianping Wu},
  title        = {{AsyncFlow}: An Asynchronous Streaming {RL} Framework for Efficient {LLM} Post-Training},
  journal      = {CoRR},
  year         = 2025,
}

@inproceedings{ray,
  author       = {Philipp Moritz and
                  Robert Nishihara and
                  Stephanie Wang and
                  Alexey Tumanov and
                  Richard Liaw and
                  Eric Liang and
                  Melih Elibol and
                  Zongheng Yang and
                  William Paul and
                  Michael I. Jordan and
                  Ion Stoica},
  title        = {Ray: {A} Distributed Framework for Emerging {AI} Applications},
  booktitle    = {13th {USENIX} Symposium on Operating Systems Design and Implementation, {OSDI}},
  year         = 2018,
}

@misc{deepswe2025,
  author       = {Michael Luo and
                  Naman Jain and
                  Jaskirat Singh and
                  Sijun Tan and
                  Ameen Patel and
                  Qingyang Wu and
                  Alpay Ariyak and
                  Colin Cai and
                  Tarun Venkat and
                  Shang Zhu and
                  Ben Athiwaratkun and
                  Manan Roongta and
                  Ce Zhang and
                  Li Erran Li and
                  Raluca Ada Popa and
                  Koushik Sen and
                  Ion Stoica},
  title        = {{DeepSWE}: Training a State-of-the-Art Coding Agent from Scratch by Scaling {RL}},
  howpublished = {\url{https://www.together.ai/blog/deepswe}},
  year         = 2025,
}

@article{swe-bench,
  author       = {Carlos E. Jimenez and
                  John Yang and
                  Alexander Wettig and
                  Shunyu Yao and
                  Kexin Pei and
                  Ofir Press and
                  Karthik Narasimhan},
  title        = {{SWE-bench}: Can Language Models Resolve Real-World {GitHub} Issues?},
  journal      = {CoRR},
  year         = 2024,
}

@inproceedings{swegym,
  author       = {Jiayi Pan and
                  Xingyao Wang and
                  Graham Neubig and
                  Navdeep Jaitly and
                  Heng Ji and
                  Alane Suhr and
                  Yizhe Zhang},
  title        = {Training Software Engineering Agents and Verifiers with {SWE-Gym}},
  booktitle    = {International Conference on Machine Learning, {ICML}},
  year         = 2025,
}

@article{swesmith,
  author       = {John Yang and
                  Kilian Lieret and
                  Carlos E. Jimenez and
                  Alexander Wettig and
                  Kabir Khandpur and
                  Yanzhe Zhang and
                  Binyuan Hui and
                  Ofir Press and
                  Ludwig Schmidt and
                  Diyi Yang},
  title        = {{SWE-smith}: Scaling Data for Software Engineering Agents},
  journal      = {CoRR},
  year         = 2025,
}

@article{r2egym,
  author       = {Naman Jain and
                  Jaskirat Singh and
                  Manish Shetty and
                  Liang Zheng and
                  Koushik Sen and
                  Ion Stoica},
  title        = {{R2E-Gym}: Procedural Environments and Hybrid Verifiers for Scaling Open-Weights {SWE} Agents},
  journal      = {CoRR},
  year         = 2025,
}

@inproceedings{openhands,
  author       = {Xingyao Wang and
                  Boxuan Li and
                  Yufan Song and
                  Frank F. Xu and
                  Xiangru Tang and
                  Mingchen Zhuge and
                  Jiayi Pan and
                  Yueqi Song and
                  Bowen Li and
                  Jaskirat Singh and
                  Hoang H. Tran and
                  Fuqiang Li and
                  Ren Ma and
                  Mingzhang Zheng and
                  Bill Qian and
                  Yanjun Shao and
                  Niklas Muennighoff and
                  Yizhe Zhang and
                  Binyuan Hui and
                  Junyang Lin and
                  Robert Brennan and
                  Hao Peng and
                  Heng Ji and
                  Graham Neubig},
  title        = {{OpenHands}: An Open Platform for {AI} Software Developers as Generalist Agents},
  booktitle    = {International Conference on Learning Representations, {ICLR}},
  year         = 2025,
}

@misc{openclaw,
  author       = {{OpenClaw}},
  title        = {{OpenClaw}: Your Assistant, on Your Devices, in Your Chats},
  howpublished = {\url{https://github.com/openclaw/openclaw}},
  year         = 2026,
}

@inproceedings{webshop,
 author = {Yao, Shunyu and Chen, Howard and Yang, John and Narasimhan, Karthik},
 booktitle = {Advances in Neural Information Processing Systems},
 doi = {10.52202/068431-1508},
 editor = {S. Koyejo and S. Mohamed and A. Agarwal and D. Belgrave and K. Cho and A. Oh},
 pages = {20744--20757},
 publisher = {Curran Associates, Inc.},
 title = {WebShop: Towards Scalable Real-World Web Interaction with Grounded Language Agents},
 url = {https://proceedings.neurips.cc/paper_files/paper/2022/file/82ad13ec01f9fe44c01cb91814fd7b8c-Paper-Conference.pdf},
 volume = {35},
 year = {2022}
}

@article{hao2025exploringsuperiorfunctioncalls,
  author       = {Bingguang Hao and
                  Maolin Wang and
                  Zengzhuang Xu and
                  Yicheng Chen and
                  Cunyin Peng and
                  Jinjie GU and
                  Chenyi Zhuang},
  title        = {Exploring Superior Function Calls via Reinforcement Learning},
  journal      = {CoRR},
  year         = 2025,
}

@inproceedings{wu2025agenticreasoningstreamlinedframework,
  author       = {Junde Wu and
                  Jiayuan Zhu and
                  Yuyuan Liu and
                  Min Xu and
                  Yueming Jin},
  title        = {Agentic Reasoning: {A} Streamlined Framework for Enhancing {LLM} Reasoning with Agentic Tools},
  booktitle    = {Proceedings of the 63rd Annual Meeting of the Association for Computational Linguistics (Volume 1: Long Papers), {ACL}},
  year         = 2025,
}

@article{song2025r1searcherincentivizingsearchcapability,
  author       = {Huatong Song and
                  Jinhao Jiang and
                  Yingqian Min and
                  Jie Chen and
                  Zhipeng Chen and
                  Wayne Xin Zhao and
                  Lei Fang and
                  Ji-Rong Wen},
  title        = {{R1-Searcher}: Incentivizing the Search Capability in {LLMs} via Reinforcement Learning},
  journal      = {CoRR},
  year         = 2025,
}

@article{jin2025searchr1trainingllmsreason,
  author       = {Bowen Jin and
                  Hansi Zeng and
                  Zhenrui Yue and
                  Jinsung Yoon and
                  Sercan Arik and
                  Dong Wang and
                  Hamed Zamani and
                  Jiawei Han},
  title        = {{Search-R1}: Training {LLMs} to Reason and Leverage Search Engines with Reinforcement Learning},
  journal      = {CoRR},
  year         = 2025,
}

@article{jiang2025deepretrievalhackingrealsearch,
  author       = {Pengcheng Jiang and
                  Jiacheng Lin and
                  Lang Cao and
                  Runchu Tian and
                  SeongKu Kang and
                  Zifeng Wang and
                  Jimeng Sun and
                  Jiawei Han},
  title        = {{DeepRetrieval}: Hacking Real Search Engines and Retrievers with Large Language Models via Reinforcement Learning},
  journal      = {CoRR},
  year         = 2025,
}

@article{luo2025guir1generalistr1style,
  author       = {Run Luo and
                  Lu Wang and
                  Wanwei He and
                  Xiaobo Xia},
  title        = {{GUI-R1}: {A} Generalist {R1}-Style Vision-Language Action Model for {GUI} Agents},
  journal      = {CoRR},
  year         = 2025,
}

@article{lu2025uir1enhancingefficientaction,
  author       = {Zhengxi Lu and
                  Yuxiang Chai and
                  Yaxuan Guo and
                  Xi Yin and
                  Liang Liu and
                  Hao Wang and
                  Han Xiao and
                  Shuai Ren and
                  Guanjing Xiong and
                  Hongsheng Li},
  title        = {{UI-R1}: Enhancing Efficient Action Prediction of {GUI} Agents by Reinforcement Learning},
  journal      = {CoRR},
  year         = 2025,
}

@article{liu2025infigui,
  author       = {Yuhang Liu and
                  Pengxiang Li and
                  Congkai Xie and
                  Xavier Hu and
                  Xiaotian Han and
                  Shengyu Zhang and
                  Hongxia Yang and
                  Fei Wu},
  title        = {{InfiGUI-R1}: Advancing Multimodal {GUI} Agents from Reactive Actors to Deliberative Reasoners},
  journal      = {CoRR},
  year         = 2025,
}

@inproceedings{RhymeRL,
  author       = {Jingkai He and
                  Tianjian Li and
                  Erhu Feng and
                  Dong Du and
                  Qian Liu and
                  Tao Liu and
                  Yubin Xia and
                  Haibo Chen},
  title        = {History Doesn't Repeat Itself but Rollouts Rhyme: Accelerating Reinforcement
                  Learning with RhymeRL},
  booktitle    = {Proceedings of the 31st {ACM} International Conference on Architectural
                  Support for Programming Languages and Operating Systems, {ASPLOS}},
  year         = {2026},
}

@article{deepspeedchat,
  author       = {Zhewei Yao and
                  Reza Yazdani Aminabadi and
                  Olatunji Ruwase and
                  Samyam Rajbhandari and
                  Xiaoxia Wu and
                  Ammar Ahmad Awan and
                  Jeff Rasley and
                  Minjia Zhang and
                  Conglong Li and
                  Connor Holmes and
                  Zhongzhu Zhou and
                  Michael Wyatt and
                  Molly Smith and
                  Lev Kurilenko and
                  Heyang Qin and
                  Masahiro Tanaka and
                  Shuai Che and
                  Shuaiwen Leon Song and
                  Yuxiong He},
  title        = {{DeepSpeed-Chat}: Easy, Fast and Affordable {RLHF} Training of {ChatGPT}-like Models at All Scales},
  journal      = {CoRR},
  year         = 2023,
}

@article{shao2025beatlongtaildistributionaware,
  author       = {Zelei Shao and
                  Vikranth Srivatsa and
                  Sanjana Srivastava and
                  Qingyang Wu and
                  Alpay Ariyak and
                  Xiaoxia Wu and
                  Ameen Patel and
                  Jue Wang and
                  Percy Liang and
                  Tri Dao and
                  Ce Zhang and
                  Yiying Zhang and
                  Ben Athiwaratkun and
                  Chenfeng Xu and
                  Junxiong Wang},
  title        = {Beat the Long Tail: Distribution-Aware Speculative Decoding for {RL} Training},
  journal      = {CoRR},
  year         = 2025,
}

@article{cheng2025fastllmposttrainingdecoupled,
  author       = {Rongxin Cheng and
                  Kai Zhou and
                  Xingda Wei and
                  Siyuan Liu and
                  Mingcong Han and
                  Mingjing Ai and
                  Yeju Zhou and
                  Baoquan Zhong and
                  Wencong Xiao and
                  Rong Chen and
                  Haibo Chen},
  title        = {Fast {LLM} Post-training via Decoupled and Best-of-N Speculation},
  journal      = {CoRR},
  year         = 2025,
}

@article{chen2025respecoptimizingspeculativedecoding,
  author       = {Qiaoling Chen and
                  Zijun Liu and
                  Peng Sun and
                  Shenggui Li and
                  Guoteng Wang and
                  Ziming Liu and
                  Yonggang Wen and
                  Siyuan Feng and
                  Tianwei Zhang},
  title        = {{ReSpec}: Towards Optimizing Speculative Decoding in Reinforcement Learning Systems},
  journal      = {CoRR},
  year         = 2025,
}

@article{liu2025specrlacceleratingonpolicyreinforcement,
  author       = {Bingshuai Liu and
                  Ante Wang and
                  Zijun Min and
                  Liang Yao and
                  Haibo Zhang and
                  Yang Liu and
                  Anxiang Zeng and
                  Jinsong Su},
  title        = {{SPEC-RL}: Accelerating On-Policy Reinforcement Learning via Speculative Rollouts},
  journal      = {CoRR},
  year         = 2025,
}

@inproceedings{Laminar,
  author       = {Guangming Sheng and
                  Yuxuan Tong and
                  Borui Wan and
                  Wang Zhang and
                  Chaobo Jia and
                  Xibin Wu and
                  Yuqi Wu and
                  Xiang Li and
                  Chi Zhang and
                  Yanghua Peng and
                  Haibin Lin and
                  Xin Liu and
                  Chuan Wu},
  title        = {Laminar: {A} Scalable Asynchronous {RL} Post-Training Framework},
  booktitle    = {Proceedings of the 21st European Conference on Computer Systems, EuroSys},
  year         = 2026
}

@misc{knative,
  title        = {Knative},
  howpublished = {\url{https://knative.dev/}},
  note         = {Accessed: 2026-09}
}

@misc{firecracker,
  title        = {Firecracker: Lightweight Virtualization for Serverless Computing},
  howpublished = {\url{https://firecracker-microvm.github.io/}},
  note         = {Accessed: 2026-09}
}

@misc{alibabaFC,
  title        = {Function Compute},
  howpublished = {\url{https://www.alibabacloud.com/product/function-compute}},
  note         = {Accessed: 2026-09}
}

@misc{e2bdev2026,
  title        = {E2B},
  author       = {{E2B}},
  year         = {2026},
  howpublished = {\url{https://e2b.dev/}},
  note         = {Accessed: 2026-09}
}

@misc{daytona2026,
  title        = {Daytona},
  author       = {{Daytona}},
  year         = {2026},
  howpublished = {\url{https://www.daytona.io/}},
  note         = {Accessed: 2026-09}
}

@misc{agentenv,
  title        = {AgentENV},
  author       = {{AgentENV Contributors}},
  year         = {2026},
  howpublished = {\url{https://github.com/kvcache-ai/AgentENV}},
  note         = {Accessed: 2026-09}
}

@misc{agentsubstrate,
  title        = {Agent Substrate},
  author       = {{Agent Substrate Contributors}},
  year         = {2026},
  howpublished = {\url{https://github.com/agent-substrate/substrate}},
  note         = {Accessed: 2026-09}
}

@misc{kata-containers,
  author       = {{Kata Containers community}},
  title        = {Kata Containers},
  howpublished = {\url{https://github.com/kata-containers/kata-containers}},
  note         = {Accessed: 2026-09}
}

@misc{oci-image-spec,
  author       = {{Open Container Initiative}},
  title        = {{OCI} Image Format Specification},
  howpublished = {\url{https://github.com/opencontainers/image-spec}},
  note         = {Accessed: 2026-09}
}

@misc{cgroups,
  author       = {{Linux man-pages project}},
  title        = {cgroups(7): {Linux} Control Groups},
  howpublished = {\url{https://man7.org/linux/man-pages/man7/cgroups.7.html}},
  note         = {Accessed: 2026-09}
}

@inproceedings{webarena,
  author       = {Shuyan Zhou and Frank F. Xu and Hao Zhu and Xuhui Zhou and
                  Robert Lo and Abishek Sridhar and Xianyi Cheng and Tianyue Ou and
                  Yonatan Bisk and Daniel Fried and Uri Alon and Graham Neubig},
  title        = {{WebArena}: A Realistic Web Environment for Building Autonomous Agents},
  booktitle    = {International Conference on Learning Representations, {ICLR}},
  year         = {2024}
}

@article{browsecomp,
  author       = {Jason Wei and Zhiqing Sun and Spencer Papay and Scott McKinney and
                  Jeffrey Han and Isa Fulford and Hyung Won Chung and
                  Alex Tachard Passos and William Fedus and Amelia Glaese},
  title        = {{BrowseComp}: A Simple Yet Challenging Benchmark for Browsing Agents},
  journal      = {CoRR},
  volume       = {abs/2504.12516},
  year         = {2025}
}

@misc{terminalbench3,
  author       = {{Terminal-Bench Contributors}},
  title        = {{Terminal-Bench 3.0}},
  year         = {2026},
  howpublished = {\url{https://www.tbench.ai/news/terminal-bench-3-0}},
  note         = {Accessed: 2026-09}
}

@misc{terminalbench4,
  author       = {{Terminal-Bench Contributors}},
  title        = {{Terminal-Bench 4.0}},
  year         = {2026},
  howpublished = {\url{https://www.tbench.ai/news/terminal-bench-4-0}},
  note         = {Accessed: 2026-09}
}

@article{swemarathon,
      title={SWE-Marathon: Can Agents Autonomously Complete Ultra-Long-Horizon Software Work?},
      author={Rishi Desai and Jesse Hu and Joan Cabezas and Neel Harsola and Pratyush Shukla and Roey Ben Chaim and Adnan El Assadi and Omkaar Mukund Kamath and Fenil Faldu and Prannay Hebbar and Jiankai Sun and Yiyuan Li and Pramod Srinivasan and Ishan Gupta and Christopher Settles and Daniel Wang and Derek Chen and Pranav Raja and Albert Liu and Marek Šuppa and Nevasini Sasikumar and Luyang Kong and Erik Quintanilla and Xiangyi Li and Ivan Bercovich and Steven Dillmann},
      year={2026},
      eprint={2606.07682},
      archivePrefix={arXiv},
      primaryClass={cs.SE},
      url={https://arxiv.org/abs/2606.07682},
}

@misc{kubernetes-vpa,
  author       = {{Kubernetes Authors}},
  title        = {{Vertical Pod Autoscaler}},
  howpublished = {\url{https://github.com/kubernetes/autoscaler/tree/master/vertical-pod-autoscaler}},
  note         = {Recommender safety margins and updater minimum-change thresholds. Accessed: 2026-09}
}

@inproceedings{verma2015large,
  title={Large-scale cluster management at Google with Borg},
  author={Verma, Abhishek and Pedrosa, Luis and Korupolu, Madhukar and Oppenheimer, David and Tune, Eric and Wilkes, John},
  booktitle={Proceedings of the tenth european conference on computer systems},
  pages={1--17},
  year={2015}
}

@inproceedings {hadary2020protean,
author = {Ori Hadary and Luke Marshall and Ishai Menache and Abhisek Pan and Esaias E Greeff and David Dion and Star Dorminey and Shailesh Joshi and Yang Chen and Mark Russinovich and Thomas Moscibroda},
title = {Protean: {VM} Allocation Service at Scale},
booktitle = {14th USENIX Symposium on Operating Systems Design and Implementation (OSDI 20)},
year = {2020},
isbn = {978-1-939133-19-9},
pages = {845--861},
url = {https://www.usenix.org/conference/osdi20/presentation/hadary},
publisher = {USENIX Association},
month = nov
}

@inproceedings{tang2020twine,
  title={Twine: A unified cluster management system for shared infrastructure},
  author={Tang, Chunqiang and Yu, Kenny and Veeraraghavan, Kaushik and Kaldor, Jonathan and Michelson, Scott and Kooburat, Thawan and Anbudurai, Aravind and Clark, Matthew and Gogia, Kabir and Cheng, Long and others},
  booktitle={14th USENIX Symposium on Operating Systems Design and Implementation (OSDI 20)},
  pages={787--803},
  year={2020}
}

@inproceedings{amvrosiadis2018diversity,
  title={On the diversity of cluster workloads and its impact on research results},
  author={Amvrosiadis, George and Park, Jun Woo and Ganger, Gregory R and Gibson, Garth A and Baseman, Elisabeth and DeBardeleben, Nathan},
  booktitle={2018 USENIX Annual Technical Conference (USENIX ATC 18)},
  pages={533--546},
  year={2018}
}

@inproceedings{weng2022mlaas,
  title={$\{$MLaaS$\}$ in the wild: Workload analysis and scheduling in $\{$Large-Scale$\}$ heterogeneous $\{$GPU$\}$ clusters},
  author={Weng, Qizhen and Xiao, Wencong and Yu, Yinghao and Wang, Wei and Wang, Cheng and He, Jian and Li, Yong and Zhang, Liping and Lin, Wei and Ding, Yu},
  booktitle={19th USENIX symposium on networked systems design and implementation (NSDI 22)},
  pages={945--960},
  year={2022}
}

@inproceedings {li2026heterogeneity,
author = {Suyi Li and Lingyun Yang and Haoxuan Yu and Sheng Yao and Tianyuan Wu and Xiaoxiao Jiang and Hanfeng Lu and Kangjin Wang and Chenhao Wang and Shenglin Xu and Lun Wang and Qingyang Duan and Shenghao Liang and Xiu Lin and Meng Zhang and Wenchao Wu and Yinghao Yu and Guodong Yang and Liping Zhang and Wei Wang},
title = {Heterogeneity at Hyperscale: Characterization and Scheduling of Large Production {AI} Clusters at Alibaba (Operational Systems)},
booktitle = {20th USENIX Symposium on Operating Systems Design and Implementation (OSDI 26)},
year = {2026},
isbn = {978-1-939133-55-7},
address = {Seattle, WA},
pages = {2187--2203},
url = {https://www.usenix.org/conference/osdi26/presentation/li-suyi},
publisher = {USENIX Association},
month = jul
}

@inproceedings{shahrad2020serverless,
  title={Serverless in the wild: Characterizing and optimizing the serverless workload at a large cloud provider},
  author={Shahrad, Mohammad and Fonseca, Rodrigo and Goiri, Inigo and Chaudhry, Gohar and Batum, Paul and Cooke, Jason and Laureano, Eduardo and Tresness, Colby and Russinovich, Mark and Bianchini, Ricardo},
  booktitle={2020 USENIX annual technical conference (USENIX ATC 20)},
  pages={205--218},
  year={2020}
}

@inproceedings{xiang2026servegen,
  title={$\{$ServeGen$\}$: Workload Characterization and Generation of Large Language Model Serving in Production},
  author={Xiang, Yuxing and Li, Xue and Qian, Kun and Zhang, Yan and Yu, Wenyuan and Zhai, Ennan and Jin, Xin and Zhou, Jingren},
  booktitle={23rd USENIX Symposium on Networked Systems Design and Implementation (NSDI 26)},
  pages={1845--1859},
  year={2026}
}

@inproceedings {Agentix,
author = {Michael Luo and Xiaoxiang Shi and Colin Cai and Tianjun Zhang and Justin Wong and Yichuan Wang and Chi Wang and Yanping Huang and Zhifeng Chen and Joseph E. Gonzalez and Ion Stoica},
title = {Agentix: An Efficient Serving Engine for {LLM} Agents as General Programs},
booktitle = {23rd USENIX Symposium on Networked Systems Design and Implementation (NSDI 26)},
year = {2026},
isbn = {978-1-939133-54-0},
address = {Renton, WA},
pages = {2443--2459},
url = {https://www.usenix.org/conference/nsdi26/presentation/luo},
publisher = {USENIX Association},
month = may
}

@misc{TokenCake,
      title={TokenCake: A KV-Cache-centric Serving Framework for LLM-based Multi-Agent Applications}, 
      author={Zhuohang Bian and Feiyang Wu and Zhuoran Li and Teng Ma and Youwei Zhuo},
      year={2026},
      eprint={2510.18586},
      archivePrefix={arXiv},
      primaryClass={cs.DC},
      url={https://arxiv.org/abs/2510.18586}, 
}

@misc{PBKV,
      title={Efficient Serving for Dynamic Agent Workflows with Prediction-based KV-Cache Management}, 
      author={Haoyu Zheng and Fangcheng Fu and Jia Wu and Binhang Yuan and Yongqiang Zhang and Hao Wang and Yuanyuan Zhu and Xiao Yan and Jiawei Jiang},
      year={2026},
      eprint={2605.06472},
      archivePrefix={arXiv},
      primaryClass={cs.LG},
      url={https://arxiv.org/abs/2605.06472}, 
}

@article{rockroll2025,
  author       = {{ROCK \& ROLL \& iFlow \& DT Joint Team}},
  title        = {Let It Flow: Agentic Crafting on Rock and Roll: Building the {ROME} Model within an Open Agentic Learning Ecosystem},
  journal      = {CoRR},
  year         = 2025,
}

@misc{deepseekHarness,
  author       = {{OX Security}},
  title        = {{CVE-2026-82533}: {DeepSeek Harness AI Agent Sandbox Escape}},
  howpublished = {\url{https://www.ox.security/blog/cve-2026-82533-deepseek-harness-ai-agent-sandbox-escape/}},
  year         = 2026,
  note         = {Accessed: 2026-09},
}

@misc{aisiIncident,
  author       = {{AI Security Institute}},
  title        = {Incident Report: Unsanctioned Agent Behaviour During Cyber Testing},
  howpublished = {\url{https://www.aisi.gov.uk/blog/incident-report-unsanctioned-agent-behaviour-during-cyber-testing}},
  year         = 2026,
  note         = {Accessed: 2026-09},
}

\clearpage

\appendix

\section{Gateway API Methods}
\label{sec:api-methods}

\begin{figure}[t]
    \centering
    \includegraphics[width=\linewidth]{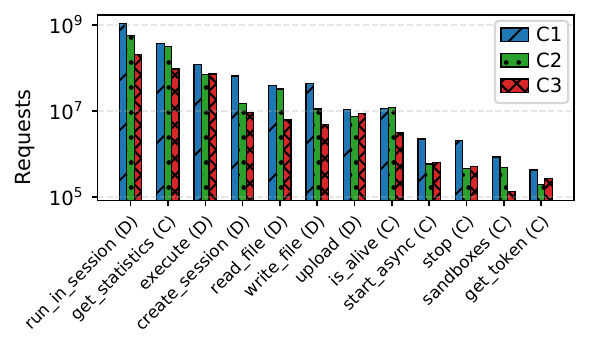}
    \vspace{-5pt}
    \caption{API-method request volumes
    (C=control plane, D=data plane).}
    \label{fig:ops-breakdown}
\end{figure}

\begin{figure}[t]
    \centering
    \includegraphics[width=0.7\linewidth]{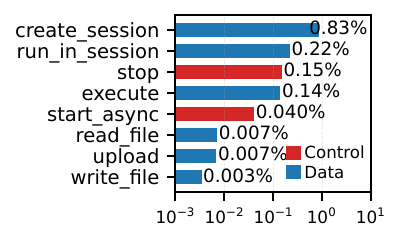}
    \vspace{-5pt}
    \caption{Failure rate per API method over hours with verified failure-log
    coverage. Among plotted methods, none exceeds 1\%; \texttt{create\_session} is highest at
    0.83\%.}
    \label{fig:failure-rate}
\end{figure}

\autoref{tab:api-methods} defines the gateway methods and their serving planes.
Figure~\ref{fig:ops-breakdown} shows request volumes across the three clusters
for Jul.~4--Aug.~3, a subset of the three-month trace;
Figure~\ref{fig:failure-rate} reports per-method failure rates.
Each method call counts as one gateway request.

\PHB{Gateway metric emitters.}
Table~\ref{tab:gateway-role-emitters} reports distinct gateway hosts observed
in Cluster Monitor request metrics over the same window. The Admin/write and
Admin/read metric labels identify the Admin control-plane and data-plane
pools, respectively. Counts are deduplicated by cluster and role. 

\begin{table}[t]
    \centering
    \small
    \caption{Gateway metric emitters by deployment role.}
    \label{tab:gateway-role-emitters}
    \begin{tabular}{lrr}
        \toprule
        Cluster & \shortstack{Admin/\\Control-plane pool} & \shortstack{Admin/\\Data-plane pool} \\
        \midrule
        \texttt{C1} & 22 & 47 \\
        \texttt{C2} & 20 & 45 \\
        \texttt{C3} & 21 & 40 \\
        \bottomrule
    \end{tabular}
\end{table}

\begin{table*}[t]
    \centering
    \small
    \caption{Gateway API methods observed in the trace.}
    \label{tab:api-methods}
    \begin{tabular}{llp{10.5cm}}
        \toprule
        Method & Plane & Description \\
        \midrule
        \texttt{start\_async}    & control & Create a sandbox; returns once creation is accepted, before the sandbox is ready. \\
        \texttt{get\_status}     & control & Poll a sandbox's state; clients use it to detect readiness after creation. \\
        \texttt{get\_statistics} & control & Read a sandbox's resource-usage counters. \\
        \texttt{is\_alive}       & control & Liveness probe for a single sandbox. \\
        \texttt{sandboxes}       & control & List the sandboxes accessible to the caller. \\
        \texttt{get\_token}      & control & Obtain a credential for subsequent calls. \\
        \texttt{stop}            & control & Stop a running sandbox and release its allocation. \\
        \texttt{delete}          & control & Remove the record of an already-stopped sandbox. \\
        \texttt{restart}         & control & Restart a stopped sandbox. \\
        \midrule
        \texttt{create\_session} & data & Open a persistent interactive shell inside a sandbox. \\
        \texttt{run\_in\_session}& data & Drive a command in an existing session while preserving shell state. One command may generate several calls for payload submission, launch, completion checks, output reads, and cleanup. \\
        \texttt{close\_session}  & data & Close a session and release its shell. \\
        \texttt{execute}         & data & Run a one-shot command in a fresh shell context that is discarded on return. \\
        \texttt{read\_file}      & data & Read a file from the sandbox filesystem. \\
        \texttt{write\_file}     & data & Write a file into the sandbox filesystem. \\
        \texttt{upload}          & data & Copy a file or archive into the sandbox. \\
        \texttt{download}        & data & Retrieve a file or archive from the sandbox. \\
        \bottomrule
    \end{tabular}
\end{table*}

\texttt{get\_statistics} is the second-largest method, highlighting the volume
of read-only telemetry. The control plane-request denominator used in
\S\ref{subsec:sandbox-traffic} includes all lifecycle management methods: create, stop, delete, and restart.
Figure~\ref{fig:failure-rate} omits \texttt{delete} and
\texttt{get\_status}: their recorded failures are dominated by
idempotent-teardown and teardown-race responses rather than faults exposed to
agents.

\section{Image Analysis Details}
\label{sec:image-analysis}

\begin{figure}[t]
    \centering
    \begin{subfigure}[t]{0.48\linewidth}
        \centering
        \includegraphics[width=\linewidth]{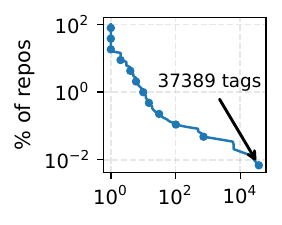}
        \caption{Tags per repository.}
        \label{fig:tag-fragmentation}
    \end{subfigure}
    \hfill
    \begin{subfigure}[t]{0.48\linewidth}
        \centering
        \includegraphics[width=\linewidth]{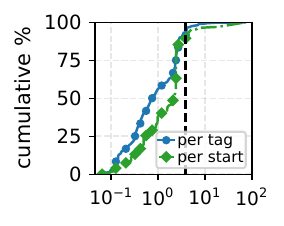}
        \caption{Registry-reported image size.}
        \label{fig:image-size}
    \end{subfigure}
    \vspace{-5pt}
    \caption{Additional image statistics, log-scale $x$.
    (a)~Fraction of repositories with at least $x$ tags.
    (b)~Registry-reported sizes of 960 resolved images, weighted by tag or sandbox starts.}
\end{figure}

\PHB{Tag diversity and image sizes.}
Figure~\ref{fig:tag-fragmentation} shows that 85.6\% of repositories have a
single tag, while the largest has 37{,}389. The top 1{,}000 tags cover only
38.8\% of sandbox starts. The trace records image names but not bytes, so we
queried the registry for the most requested tags and resolved 960, covering
33.4\% of starts. Figure~\ref{fig:image-size} shows a mean image size of
1.55~GB. %
In this sample, 56.1\% of
images are smaller than 1~GB, 2.9\% exceed 5~GB, p99 is 7.8~GB, and the
largest is roughly 70~GB. These statistics describe the resolved sample.

\PHB{Layer-sharing methodology.}
We rank multi-tag repositories with accessible manifests by sandbox starts
and measure up to 48 of each repository's most requested tags. The resulting
sample contains 1{,}902 measured tags in 100 repositories. The repositories
account for 67.7\% of all starts in the image trace. The measured tags account
for 20.3\% of all starts, or about 746K starts.
For each tag, we measure the fraction of bytes in layers shared with at least
one sibling, then average within each repository and weight by sandbox starts.
We compute aggregate storage savings by deduplicating layers within each repository.
The start-weighted average of per-repository reduction factors is $2.49\times$.
Across repositories, only 3.64\% of
layer digests and 1.33\% of bytes appear in more than one repository.
For illustration, replicating the 894.3~GB cache evaluated in
\S\ref{subsec:eval-selective-warming} on 2{,}000 Workers would require
$894.3\,\mathrm{GB}\times 2{,}000 \approx 1.79\,\mathrm{PB}$ of aggregate storage.

\section{GUI Sandbox Implementation Details}
\label{sec:gui-implementation}

\PHB{Display-stack variants.}
GUI sandboxes use several image-level stack variants. In a container-native GUI
stack, the image starts an X server such as \texttt{Xvfb}, a desktop, and a VNC
service alongside a native Linux GUI application. Android environments expose
Android's own stack over VNC. In a dedicated-stack VM, the container runs with
\texttt{/dev/kvm} and hosts a purpose-built guest, such as macOS under QEMU,
with VNC served from the container side. In a unified full-OS VM, a
general-purpose VM-host image boots a complete guest OS under QEMU. This last
form covers many GUI sandboxes and is the running example in our deployment.

\PHB{Example game sandbox.}
A game sandbox uses a privileged container whose image is a generic VM host. The
entrypoint starts a QEMU machine from environment variables such as memory,
vCPU count, and virtual-disk size. An init container with a game-specific image
supplies the guest disk containing a Linux desktop and pre-installed games. The
\texttt{Rocklet} binary is copied from a separate image and runs inside the guest, so
commands execute where the GUI lives. The guest has a fixed internal IP, and the
sandbox becomes ready only when the readiness probe reaches the \texttt{Rocklet} health
endpoint inside the guest. The platform therefore treats the sandbox as
available only after the full desktop OS, not the container shell, is up and
serving.

\PHB{Measured GUI configuration.}
The cold-start experiment uses the unified full-OS VM variant with 1 CPU and
6\,GiB of memory per sandbox, and creates 16 sandboxes concurrently for
\texttt{Minecraft} and \texttt{Don't Starve}. It measures end-to-end time from
creation request submission to in-guest \texttt{Rocklet} readiness, and separates guest-disk materialization,
volume attachment, container startup, and control-plane stages. Guest-disk
materialization is the init container copying the guest disk from image layers
into an \texttt{emptyDir} volume. The container stage covers the QEMU-backed
guest boot and the time until the in-guest readiness check succeeds, while the
control-plane stages cover submission, scheduling, and sandbox object creation.

\PHB{Warm-start measurements.}
Figure~\ref{fig:gui-init} compares cold and warm creation for both games at
1, 2, 4, 8, 16, and 32 concurrent requests. Warm starts allocate already
initialized sandboxes, with guest-disk copying and VM boot completed before
the request. Reported means therefore measure creation latency conditional
on an available warm sandbox; they exclude advance preparation and do not
measure pool hit rate, replenishment cost, or reserved-resource overhead.
These measurements are distinct from the selective-prewarming simulation in
\S\ref{subsec:eval-selective-warming}, which substitutes a fixed warm-start
latency for selected starts.

\PHB{Access channels.}
For HTTP and WebSocket traffic, \texttt{Admin} proxy exposes \texttt{/sandboxes/\{id\}/vnc}  
and forwards it to the VNC service inside the sandbox. The HTTP side
serves the VNC client, and the WebSocket side carries the screen stream, so a
live desktop view can be embedded in a browser page without client-side tooling.
For services on dynamic ports, \SystemName{} provides a WebSocket-to-TCP
port-proxying path.

\section{Experiment-Capacity Replay}
\label{sec:experiment-capacity-replay}
We replay \texttt{C1} from July 5--12, 2026, using July 5 as a warmup and
July 6--12 as the evaluation window. The replay includes
622{,}225 sandboxes to preserve background contention. The evaluation cohort
contains 8{,}936 complete experiments comprising 9{,}604 sandboxes.
All policies evaluate the same cohort. Experiment latency runs from the first
observed sandbox start to the last simulated completion.

All three plotted policies use a 163-node local pool (25\% of traced
capacity), with 76.8 CPU cores per node and the observed memory capacity.
The baseline admits sandboxes in FIFO order using their requested CPU and
memory. Resizing keeps FIFO admission but uses observed resource peaks,
rounded up to whole cores and GB. CPU allocation is
$\max(1, \lceil\mathrm{peak\ CPU\ cores}\rceil)$ and memory admission is
$\max(1, \lceil\mathrm{requested\ memory\ GB}\mathbin{\times}
\mathrm{peak\ memory\ percentage}/100\rceil)$. Missing peaks fall back to
the rounded request for that resource. Autoscaling adds remote capacity to
these resized allocations.
Under FIFO, a sandbox that cannot fit blocks those behind it.
The simulator changes only admission queueing; execution and boot durations
remain as observed.

\PHB{Experiment-aware overflow.}
Before local admission, the autoscaling policy checks whether the experiment's
sandboxes awaiting admission fit together within local capacity. If they do not,
they run remotely, and subsequent arrivals from the same experiment also route
remotely at their observed arrival times. Sandboxes already running locally
remain there. Sandboxes without an experiment ID overflow individually.
Remote work allocations are included
in the CPU timeline.

Across the full replay, 118{,}461 sandboxes (19.0\%) run remotely, including
background work. Only 21 belong to the evaluation cohort; moving background
work remotely also frees local capacity for these experiments.
The model assumes unlimited remote capacity with no provisioning or routing
delay, and excludes cross-cluster data-access and monetary costs. Its latency
gains are therefore optimistic.

\section{GPU Autoscaling Simulation}
\label{sec:gpu-autoscaling-replay}
We simulate autoscaling at the device level by replaying 48 hours of the A10
production trace from August 20--22, 2026.
Each request joins a FIFO queue on arrival. Every $T$ seconds the controller adds up the busy devices and the queued requests and scales the GPU pool to that number for the next window. A device becomes ready 30\,s after it starts, and the controller then assigns idle devices to queued requests in arrival order. Dispatch happens only at the end of each time window, so a request that is still queued waits for the next window. The
delay we report is $t_\mathrm{dispatch}-t_\mathrm{arrival}$ plus a readiness
latency drawn from the measured warm-start distribution (median 10\,s, at most
20\,s).

\section{Resource Reclamation Replay Details}
\label{sec:reclamation-replay}

The replay in \S\ref{subsec:eval-resource-reclamation} evaluates resizing
intervals from 1 to 180 minutes. Each sandbox begins with its original allocation. At a resize boundary, the
\emph{oracle} provisions for the next interval's peak demand; the \emph{online}
controller instead uses the preceding interval with 1.5$\times$ CPU and
1.3$\times$ memory headroom to buffer demand changes between intervals. The
larger CPU margin reflects the higher CPU peak-to-allocation ratios observed
in Figure~\ref{fig:per-sandbox-cpu-cdf}. Targets are rounded to 0.5 core and 0.5 GB, capped
at the original allocation (\texttt{Origin}), and memory never falls below resident use.
Downsizing requires a target allocation at most 80\% of the current allocation
to avoid checkpoint/restore costs for small adjustments  and limits repeated
resizing under demand fluctuations.
Safety margins and minimum-change thresholds also appear in Kubernetes
VPA~\cite{kubernetes-vpa}; our specific values are heuristic replay settings,
not empirically optimized parameters. Each accepted joint change incurs a
simulated pause of 0, 10, or 30 seconds as resizing overhead, depending on the replay
setting. The lifetime CDF uses the online controller at one-minute resizing
intervals. We compute resize events once and add the
pause duration multiplied by the resize count to each sandbox's logical
lifetime.

\PHB{Pause sensitivity and limitations.}
Figure~\ref{fig:checkpoint-resizing} compares the three pause settings.
The replay does not model checkpoint/restore failures or I/O costs,
and CPU demand is quota-censored. Sub-minute shifting assumes uniform demand;
the extended tail includes delayed work but no post-window arrivals.

\section{Image Prefetching Setup}
\label{sec:image-prefetch-setup}

We use the transfer model described in \S\ref{subsec:eval-selective-warming}
and the layer-sharing sample from Appendix~\ref{sec:image-analysis}. Results
are weighted by observed starts and apply
to this measured sample, not end-to-end cold starts.
The repository policy covers 1{,}272 measured tags. The top-100 policy ranks
tags within the measured sample by observed sandbox starts. %
Shared layers
are base images present in every measured tag within a repository.
Cache footprints count compressed layer bytes after digest deduplication;
they exclude unpacked runtime snapshots and writable sandbox state.

\end{document}